\documentclass[lettersize,journal]{IEEEtran}

\usepackage{amsmath,amssymb,amsfonts}
\usepackage{algorithmic}
\usepackage{algorithm}
\usepackage{array}
\usepackage{multirow}
\usepackage[caption=false]{subfig}
\usepackage{textcomp}
\usepackage{stfloats}
\usepackage{url}
\usepackage{verbatim}
\usepackage{graphicx}
\usepackage{cite}
\usepackage{soul}
\usepackage{booktabs}
\usepackage{xr-hyper}
\usepackage{hyperref}
\usepackage[table, dvipsnames]{xcolor}
\usepackage{todonotes}
\usepackage{orcidlink}

\usepackage{minted}
\usepackage{tabularx}
\usepackage{tcolorbox}
\usepackage{placeins}
\usepackage{doi}

\usepackage{amsthm}
\newtheorem{proposition}{Proposition}

\definecolor{reviewercolor}{RGB}{245, 245, 245}
\definecolor{revisedblue}{RGB}{0, 0, 200}

\DeclareRobustCommand{\blackcircled}[1]{%
  \tikz[baseline=(char.base)]{
    \node[shape=circle, fill=black, inner sep=1pt] (char)
      {\textcolor{white}{\text{#1}}};
  }%
}

\title{Pegasus: Probabilistic Performance Guarantees for On-Demand Provisioning of Service Compositions}

\author{
Boris Sedlak~\orcidlink{0009-0001-2365-8265},~\IEEEmembership{Member,~IEEE},\
Milos Gravara~\orcidlink{0009-0006-7986-5243},~\IEEEmembership{Member,~IEEE},\
V\'ictor Casamayor Pujol~\orcidlink{0000-0003-2830-8368},~\IEEEmembership{Member,~IEEE},\
Stefan Nastic~\orcidlink{0000-0003-0410-6315},~\IEEEmembership{Member,~IEEE},\
Schahram Dustdar~\orcidlink{0000-0001-6872-8821},~\IEEEmembership{Fellow,~IEEE}%
\thanks{B. Sedlak, M. Gravara, S. Nastic, and S. Dustdar are with the Distributed Systems Group, TU Wien, Vienna, Austria (e-mail: b.sedlak@dsg.tuwien.ac.at; m.gravara@dsg.tuwien.ac.at; s.nastic@dsg.tuwien.ac.at; dustdar@dsg.tuwien.ac.at).}%
\thanks{V. Casamayor Pujol is with the Department of Engineering, Universitat Pompeu Fabra, Barcelona, Spain and S. Dustdar is with ICREA (e-mail: v.casamayor@upf.edu; schahram.dustdar@upf.edu).}%
}

\usepackage{flushend} 
\begin{document}



\maketitle 

\begin{abstract}
Service providers commonly need to bound performance goals, such as the probability that tail latency will stay below a threshold. 
Such guarantees are usually based on extensive benchmarking data, which requires providers to deploy entire applications across various configurations. Moreover, agentic environments, where services are generated, composed, and configured on demand, produce spaces that are too vast for empirical benchmarking.
This paper presents \textit{Pegasus}, a framework that provides end-to-end performance bounds of service compositions, using only isolated service benchmarks. \textit{Pegasus} learns each service's execution time through a Gaussian Process, extracts a conservative queuing bound according to missing evidence, and composes the services with the arrival process in closed form, at a cost linear in the number of services. On 15 compositions of 3--6 services across audio, lidar, and vision applications, \textit{Pegasus} holds on every composition at a median of $1.97\times$ the measured $P_{95}$ latency, whereas baselines either fail, or only hold at $4.94\times$. \textit{Pegasus} needs about 50 benchmark runs per service for providing a reliable guarantee, and it bounds a 63-service application in roughly 10\,s. Thus, \textit{Pegasus} allows providers to give performance guarantees \textit{before} deploying a whole service composition.


\end{abstract}



\section{Introduction}
\label{sec:introduction}
Large Language Models (LLMs) are disrupting traditional software development~\cite{fan_large_2023}. Where services were once developed, configured, and deployed manually, LLMs now enable their automatic generation~\cite{esashi_action_2026} and recomposition~\cite{meflah_natural_2026}, opening new branches of service research~\cite{aiello_paradigm_2025}. The combined vision from these works is an \textit{agentic ecosystem}, where agents continuously satisfy high-level user intents by generating, composing, and reconfiguring customized software applications and their individual services~\cite{magrans_de_abril_composable_2026}.

Service-oriented architectures provide the roles to operate such systems~\cite{papazoglou_introduction_2003}: provider and consumer agree on Service Level Agreements (SLAs) that specify the expected quality through measurable Service Level Objectives (SLOs).
For establishing an SLA, it is not enough to \emph{estimate} that tail latency (e.g., the $P_{95}$) stays below a threshold; the provider must \emph{guarantee} it with a stated probability, first, to avoid penalties for violated SLAs, and second, to improve recomposability of applications into systems of systems.
%
However, tailoring applications to individual clients and their SLOs creates a space of compositions and configurations far too large and costly to benchmark exhaustively~\cite{sedlak_large-scale_2026}. Hence, most candidate applications will lack end-to-end benchmarks \emph{prior to deployment}. 

The question is thus: 
Is there a cost-efficient alternative for bounding the performance of a service composition \textit{without} deploying and benchmarking all its services together? 
%
In search for an answer, we turned to individual, isolated service benchmarks that cover a share of each service's configuration space.
%
%
Such isolated benchmarks could be reused from any existing service execution, or created on-demand at a fraction of the cost of deploying a whole application~\cite{fu_use_2021}.
%
%
However, naive composition of per-service models fails (Section~\ref{subsec:research-challenges}): first, the end-to-end latency includes queuing time before every service, which depends on the service topology and the external arrival process; and second, prediction models err in both directions (e.g., 50\% above/below the true mean), and they do not reveal that evidence is missing when evaluated at an unseen configuration. Existing work leaves both questions open (Section~\ref{sec:related-work}): analytical models need the parameters of the exact system~\cite{gandhi_optimal_2009,iyer_performance_2019}, application-level models must be benchmarked again after every topology change~\cite{alipourfard_cherrypick_2017,venkataraman_ernest_2016}, and compositional models propagate point estimates~\cite{liang_modular_2023,geebelen_qos_2014}.

We present \emph{Pegasus}, a three-step framework for deriving an end-to-end latency bound---called a \emph{Probabilistic Performance Guarantee} (PPG)---for unseen service compositions. The PPG is exceeded with at most a given violation probability (e.g., $\epsilon=0.05$ for $P_{95}$), and holds with a given confidence. \textit{Pegasus} first models the service performance and its uncertainty from isolated benchmarks; it then estimates the queuing dynamics for a desired service topology and arrival process; finally, the end-to-end latency is bounded across the composition in closed form.
In summary, our main contributions are:
\begin{itemize}
    \item \textbf{Zero-shot performance guarantees:} \textit{Pegasus} provides end-to-end performance guarantees from isolated service benchmarks and an arbitrary target arrival process.
    \textit{Pegasus} needs an execution-time model per service for bounding composite latency. Across 15 evaluated service compositions (audio, lidar, vision), \textit{Pegasus} holds on every tested configuration at a median $1.97\times$ the measured $P_{95}$ latency (vs.\ $4.94\times$ for the only valid baseline).
    %
    \item \textbf{Guarantees under uncertainty:} \textit{Pegasus} corrects any guaranteed application performance by the uncertainty within the individual service models. Service performance is modeled through a Gaussian Process (GP), which we use to shift the expected mean execution time according to the epistemic uncertainty of unexplored service configurations. Thus, performance bounds are conservative when evidence is missing, which avoids SLA violations, but grow tighter with more evidence.
    %
    %
    \item \textbf{Linear complexity:} \textit{Pegasus} provides a closed-form solution for bounding per-service latency. Calculating the exact waiting time in a $G/G/c$ queue is computationally intractable; therefore, \textit{Pegasus} derives an upper bound using Kingman's exponential bound. For a hierarchical map-reduce application with up to 63 services, \textit{Pegasus} bounds the performance in roughly $10\,s$, including training and inference.
    This cost is linear with the number of services.
\end{itemize}


The paper is structured as follows: Section~\ref{sec:motivation} motivates the work further, Section~\ref{sec:problem-definition} provides a formal problem definition, Section~\ref{sec:pegasus-framework} describes the \textit{Pegasus} framework, which we evaluate in Section~\ref{sec:evaluation}; Section~\ref{sec:related-work} presents related work, Section~\ref{sec:discussion} discusses results, and Section~\ref{sec:conclusion} concludes the paper.

\section{Motivation}
\label{sec:motivation}

\label{subsec:motivating-example}
\label{subsec:research-challenges}

\begin{figure*}[t]
    \vspace{-10pt}
    \centering
    \subfloat[Execution times do not add up to the tail latency.]
    {\includegraphics[width=0.49\textwidth]{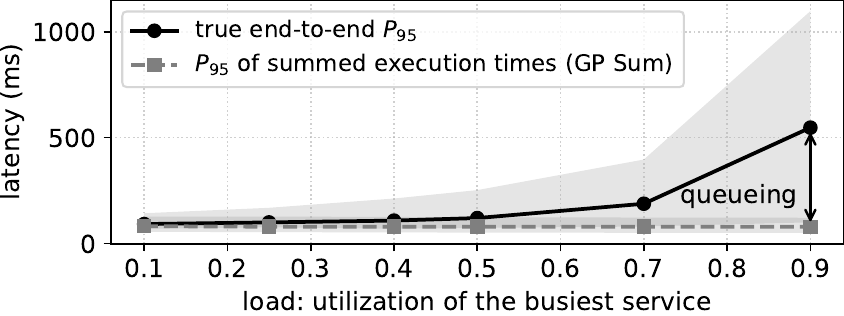}
    \label{fig:problem-a}}
    \hfill
    \subfloat[Accurate predictions are no guarantee: they err both ways.]
    {\includegraphics[width=0.49\textwidth]{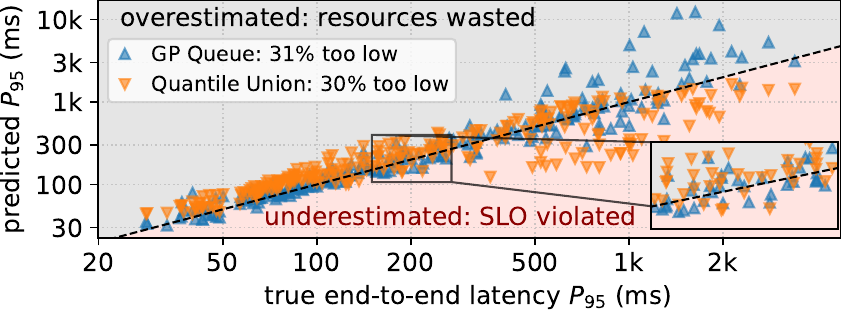}
    \label{fig:problem-b}}
    \caption{Composing per-service performance models does not yield a reliable end-to-end guarantee (three computer vision services; Poisson arrivals):
    \textbf{(a)} The $P_{95}$ of the summed per-service execution times underestimates the true end-to-end latency as load rises; the reason is queueing time rising \textit{hyperbolically} as service load grows.
    %
    \textbf{(b)} It is possible to predict composite latency, e.g., through a queueing formula of execution times (\textit{GP Queue}~\cite{allen_probability_1990}) or per-service latency quantiles (\textit{Quantile Union}); however, without end-to-end samples, the predicted $P_{95}$ (log-scale) is uncalibrated and frequently violated at 50--90\% utilization.}
    \label{fig:problems}
    \vspace{-10pt}
\end{figure*}

Consider a customer who requests a video analytics application, which could be provided as a composition of three computer vision services from our testbed (Section~\ref{sec:evaluation}). Each service can be configured in its horizontal replicas and its quality knobs (e.g., video resolution). To the customer, only SLOs matter: the \textit{end-to-end latency}, stated as a tail percentile (e.g., $P_{95}$ must stay below a threshold); also, the \textit{cost of the deployment}, and the expected \textit{video quality}. The application provider, however, never executed this exact service composition; at best, it can execute isolated benchmarks of the individual services.
%
This poses two challenges for the provider, which we outline in the following, supported by Fig.~\ref{fig:problems}. 
For completeness, we report all discussed methods also as baselines in the evaluation (Section~\ref{sec:evaluation}).


\subsection{Bounding the Waiting Time per Service}
A straightforward way to predict the end-to-end latency is to model the execution time of each service and add up the predictions~\cite{geebelen_qos_2014,iyer_performance_2019}.
We apply this to a three-service composition from Section~\ref{sec:evaluation}: per service, a regression model is fitted to 50 benchmark runs of the isolated services, each of which measures the mean execution time of one configuration over 1\,min.
The end-to-end latency of an item, however, is the sum of its execution times \textit{plus} its waiting time in the queue of every service.
%
This waiting time depends on how irregularly items enter the application (the arrival spacing), how each service releases items to the next one (the composition), and how close each service runs to its capacity (the load)~\cite{harchol2013performance}. Thus, queuing time cannot be predicted by an execution-time model, nor its composition. 
Fig.~\ref{fig:problem-a} shows that the $P_{95}$ latency of the summed execution times underestimates the end-to-end $P_{95}$ at every load, and that the gap widens as the load at the bottleneck service grows ($6.9\times$ at 90\% utilization).
%

To close this gap, service providers must account for queuing time, for which two options exist.
First, empirically, by benchmarking each candidate composition to capture its waiting time~\cite{liang_modular_2023}. However, the space of compositions and configurations is far too large to benchmark exhaustively~\cite{sedlak_large-scale_2026}. 
Second, analytically, by computing waiting times from isolated service profiles. However, in a general multi-server queue ($G/G/c$) with arbitrary arrival patterns and execution-time distributions, the exact waiting-time distribution has no closed-form solution~\cite{harchol2013performance,allen_probability_1990}.
%
\textbf{Question \#1:} How can the end-to-end tail latency of a service composition, including queueing time at every service, be derived purely from observations of individual services and a workload description?

\subsection{Accounting for Model Noise and Uncertainty}
An SLA requires a latency bound that is exceeded with at most a given probability; common performance models, however, are fitted to be accurate, which means their predictions are close to the ground truth on average, but not necessarily above it~\cite{venkataraman_ernest_2016,fanjiang_search_2016}.
Hence, predictions err in both directions: an overestimated latency wastes resources, an underestimated latency violates the SLO. Additionally, service configurations that were never deployed pose another error source: suppose a model underestimates the mean by $5$\,ms, \emph{every} item takes $5$\,ms longer, and a period of $100$ items grows by $500$\,ms.

%
We verify this for the video composition and use its isolated service benchmarks for training two queuing-aware predictors: first, a queuing formula over the predicted execution times~\cite{allen_probability_1990} (\textit{GP Queue}); and second, a sum of learned per-service latency quantiles~\cite{liang_modular_2023} (\textit{Quantile Union}). Section~\ref{sec:evaluation} describes these methods in more detail.
Fig.~\ref{fig:problem-b} shows that both predictors overestimate the latency for most configurations but underestimate it for about 30\%.
%
\textbf{Question \#2:} How can limited evidence about each service be turned into a reliable end-to-end bound that becomes more conservative when evidence is missing?

Both questions point to the same split: what must be learned (each service's execution time and the prediction uncertainty) comes from isolated benchmarks, whereas what can be derived (queuing and composition) follows analytically. Pegasus uses this split: Section~\ref{subsec:learning} learns, Section~\ref{subsec:queuing-dynamics} and~\ref{subsec:composition} derive.

\section{Problem Definition}
\label{sec:problem-definition}


\subsection{System Model}
\label{subsec:system-model}

We model a service composition $S$, also called an application, as a Directed Acyclic Graph (DAG) with vertices (services) $V = \{s_1, s_2, \dots, s_K\}$. The directed edges $E \subseteq V \times V$ between $K$ services represent the paths along which items (e.g., requests or data frames) are processed and passed on.

\vspace{3pt}
\noindent
\textbf{Services.}
Each service $s_i \in V$ runs $c_i \in \mathbb{N}$ workers that share one configuration $x_i = \langle \kappa_i, c_i \rangle$, where $\kappa_i \in \mathcal{K}_i$ are its software knobs (e.g., model size, data quality). Its CPU cores $r_i$ are sized to $x_i$, so that no worker is throttled (Assumption~\ref{asm:performance-isolation}).
A service processes up to $c_i$ items at a time, one per worker, in the order of arrival; if busy, arriving items wait in a queue.

\vspace{3pt}
\noindent
\textbf{Latency.}
The \emph{execution time} $Y_i$ at a service $s_i$ is the time from the start to the end of processing one item. Due to runtime variability (e.g., thread scheduling), $Y_i$ is a random variable whose unknown distribution $P_{Y_i}$ depends on the configuration $x_i$ and the arrival rate $\lambda$ (Assumption~\ref{asm:load-independence}).
The latency of an item at $s_i$ is its \textit{waiting time} in the queue plus its execution time: $W_i = Q_i + Y_i$. For a composition, each of the $K-1$ hops between services also adds a handover time $\eta$ (Assumption~\ref{asm:handover}). Hence, end-to-end latency is $D_S=\sum_{i=1}^{K}W_i+(K-1)\,\eta$.


\vspace{3pt}
\noindent
\textbf{Data Collection.}
For each service, empirical evidence is a sparse set of $N_i$ benchmark runs $\mathcal{D}_i = \{(x_i^{(j)}, \lambda^{(j)}, y_i^{(j)})\}_{j=1}^{N_i}$; each run measures a service in isolation at one configuration and one arrival rate, and $y_i^{(j)}$ holds the mean and spread of its execution times.
Only a small share of all compositions is benchmarked, thus, large regions of the overall configuration space ($\mathcal{K}_i \times \mathbb{N} \times \mathbb{R}_{>0}$) remain unobserved.

\vspace{3pt}
\noindent
\textbf{Workload.}
Items enter a composition at its first service according to an \emph{external arrival process}, which we describe by the gap $T$ (in seconds) between two consecutive arrivals. We define the mean arrival rate $\lambda$ (items per second) as
\begin{equation}
    \lambda = \frac{1}{\mathbb{E}[T]},
\end{equation}
and the variability of the arrivals $C_a^2$ through the squared coefficient of variation as
\begin{equation}
\label{eq:squared-coefficient}
C_a^2 = \frac{\text{Var}(T)}{\mathbb{E}[T]^2}\;,
\end{equation}
where $C_a^2=1$ would indicate Poisson arrival.

An item that leaves a service immediately enters the next one, so every downstream service receives the departures of its predecessor. Finally, $\rho_i$ is the utilization across workers of $s_i$, where $m_i = \mathbb{E}[Y_i \mid x_i, \lambda]$ is the mean execution time.
%
\begin{equation}
    \rho_i = \frac{\lambda \times m_i}{c_i}
\end{equation}

\vspace{3pt}
\noindent
\textbf{Probabilistic Performance Guarantees.}
Let $D_S$ denote the end-to-end latency in a composition $S$ under the configuration vector $\mathbf{x} = (x_1, \dots, x_K)$. $D_S$ is the time an item spends from its external arrival until it leaves the last service. Given a maximum permissible violation probability $\epsilon \in (0, 1)$ specified in an SLA, a latency bound $d_S$ must satisfy
\begin{equation}
    \mathbb{P}\left(D_S > d_S\right) \le \epsilon ,
    \label{eq:ppg}
\end{equation}
which means that $d_S$ is an upper bound on the $(1-\epsilon)$ quantile of the end-to-end latency; e.g., $\epsilon = 0.05$ for $P_{95}$ latency.

When modeling the execution-time distributions using sparse observations $\mathcal{D}_i$, any latency bound following Eq.~\eqref{eq:ppg} will inevitably contain noise and uncertainty. 
We therefore define a \emph{Probabilistic Performance Guarantee (PPG)} using two parameters: the violation probability $\epsilon$ covers the variability between items, and the confidence level $\gamma \in (0,1)$ is the probability that the learned model of a service captures its true mean execution time. A PPG is a latency bound $d_S(\mathbf{x}, \epsilon, \gamma)$ that satisfies Eq.~\eqref{eq:ppg} whenever none of the $K$ service models underestimates its mean (Section~\ref{subsec:composition}).
%

\vspace{3pt}
\noindent
\textbf{Combined Problem. }
%
Given a service composition $S$ with a configuration vector $\mathbf{x}$, an external arrival process $\lambda , C_a^2$, and a desired violation probability $\epsilon$ and confidence $\gamma$, derive the PPG $d_S(\mathbf{x}, \epsilon, \gamma)$ in a \emph{zero-shot manner}---without any end-to-end measurement of $S$. Slack translates into over-provisioned resources, so the bound should be as tight as possible.


\subsection{Foundational Assumptions}
\label{subsec:assumptions}

To obtain performance bounds for service compositions without end-to-end measurements, our framework makes the following assumptions about the problem domain:

\begin{enumerate}
    \item\label{asm:performance-isolation} \textit{Performance Isolation:}
    Services run in isolated execution environments (e.g., containers with strict CPU and memory limits), and the CPU quota per service suffices for executing all its workers without throttling. In Section~\ref{subsec:ex-chain-depth} we show the effect of violating this assumption for the accuracy of our method.
    
    \item\label{asm:multi-server}\textit{Multi-Server FIFO Services:} Every service has $c_i$ workers that share one unbounded queue and process items in the order of their arrival (i.e., FIFO). For constructing the bound, we assume that a worker receives every $c_i$-th item (\textit{cyclic assignment}), turning it into a single-server queue whose gap between two items is the sum of $c_i$ consecutive inter-arrival times. Cyclic assignment can only increase the waiting time~\cite{wolff_upper_1977}; hence, upper bounds under cyclic assignment also hold for shared queues.

    \item\label{asm:load-independence} \textit{Stationary Execution Times:} For a given configuration $x_i$ and arrival rate $\lambda$, the execution times of the items at $s_i$ are independent, identically distributed (i.i.d.) of the gaps and variability between arrivals, and independent of services before $s_i$. Their distribution still depends on $c_i$ and $\lambda$: workers raise throughput sublinearly, following the universal scalability law~\cite{gunther_guerrilla_2006}, and often execute faster at higher load (cf. Fig.~\ref{fig:results-gp-denoiser}) due to warm-starts.

    \item \label{asm:gaussian-execution-times} \textit{Sub-Gaussian Execution Times:} For any fixed configuration and arrival rate, each service's execution time $Y_i$ is sub-Gaussian with variance proxy $\sigma_i^2$. Thus, its upper tail decays at least as fast as a Gaussian distribution $\mathcal{N}(\mathbb{E}[Y_i], \sigma_i^2)$, ruling out heavy-tailed outliers.

    \item \label{asm:handover}\textit{Deterministic Handover:} Passing an item from one service to the next takes a constant platform time $\eta$ per hop, independent of the services and the load. This simplifies networking, as we acknowledge in Section~\ref{sec:discussion}.

    \item\label{asm:renewal-arrivals}\textit{Renewed External Arrivals:} The gaps $T$ between external arrivals are i.i.d., and independent of the execution times. Their Laplace transform $\mathbb{E}[e^{-\theta T}]$ is known: this covers, for example, Poisson arrivals, periodic arrivals with jitter, and gamma-distributed gaps of any $C_a^2$.

    \item\label{asm:internal-arrivals}\textit{Internal Arrivals:} Service departures cause no more waiting at its successor than external arrivals would.
    Hence, bounding every service according to the external arrival process keeps their bounds reusable across compositions. This holds exactly for Poisson arrivals with exponential execution times~\cite{burke_output_1956}, and approximately if the arrivals are at least as variable as the execution times.

\end{enumerate}


\section{Pegasus Framework}
\label{sec:pegasus-framework}
Given limited observations from isolated service benchmarks, our framework, called \textit{Pegasus}, allows bounding the performance of any potential composition and configuration of these services. This bound---the PPG---presents a probabilistic guarantee for the end-to-end latency according to an external arrival process, a violation probability $\epsilon$, and a confidence $\gamma$ in the model of each service.

\begin{figure*}
    \vspace{-10pt}
    \centering
    \includegraphics[width=1.0\linewidth]{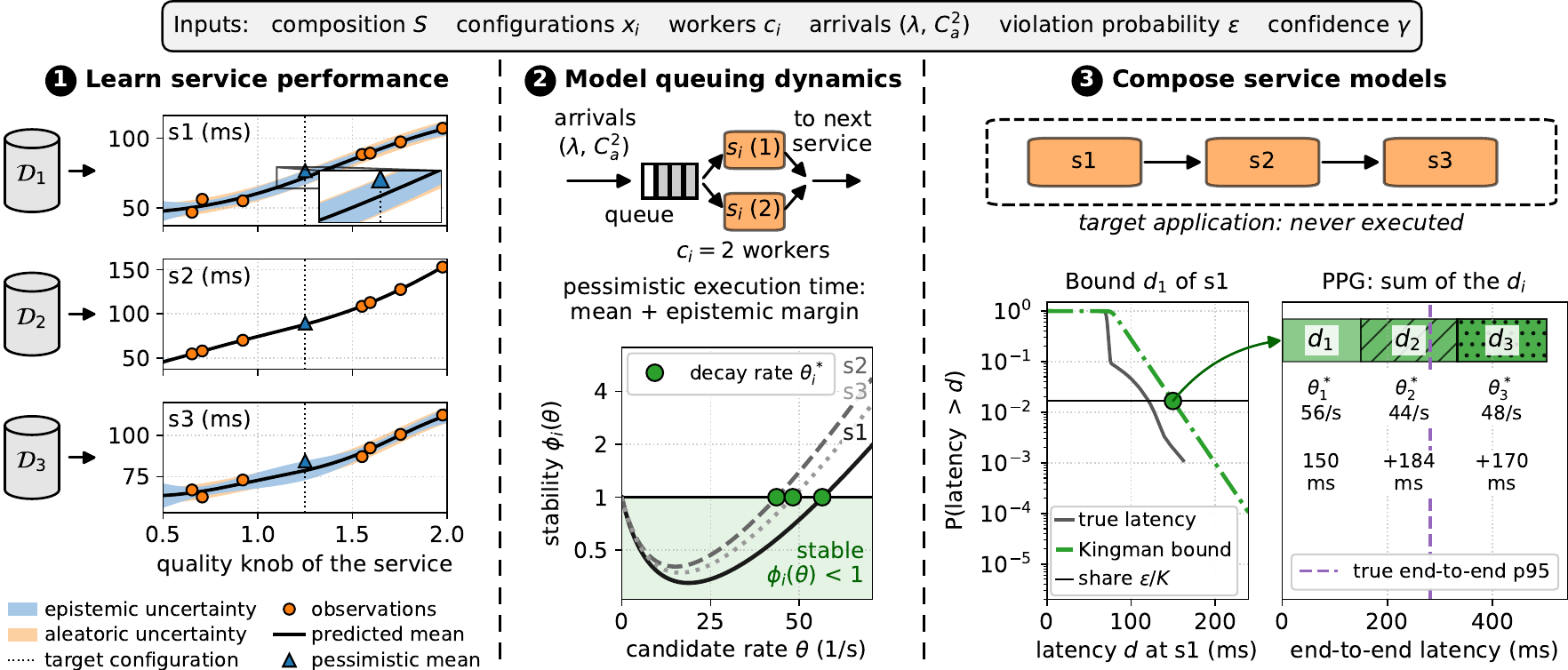}
\caption{\textit{Pegasus} bounds the end-to-end latency of a service composition that was never benchmarked end-to-end (illustrative example, K = 3). \blackcircled{1}~Per service~$s_i$, GPs trained only on isolated benchmarks $\mathcal{D}_i$ predict the mean execution time and its uncertainty at the target configuration (dotted). \blackcircled{2}~The pessimistic mean (mean plus epistemic margin), the arrival process, and the $c_i$ workers define the stability function $\phi_i(\theta)$; its crossing of 1 is the decay rate $\theta_i^*$. \blackcircled{3}~Each service's latency bound (green) is read off at the share $\epsilon/K$, giving $d_i$; the PPG $d_S(\mathbf{x},\epsilon,\gamma)$ sums the $d_i$ and lies above the true end-to-end $P{95}$ (purple).}
\label{fig:methodology-high-level}
    \vspace{-10pt}
\end{figure*}

Our methodology consists of three steps, as shown in Fig.~\ref{fig:methodology-high-level}: \blackcircled{1}~learning a probabilistic model of the execution time of each service,
\blackcircled{2}~deriving latency bounds from each service's model and arrival process, and \blackcircled{3}~composing these into a performance guarantee for a complete application.
%
Only the first step requires training data for modeling the performance of individual services; the arrival processes and the composition enter analytically in the second and third step. This separation makes the guarantee available for compositions, configurations, and arrivals that were never benchmarked.


In the following subsections, we explain the three steps in more detail. For each step, we provide details on the implementation; the full implementation is accessible on Github\footnote{\url{https://github.com/borissedlak/composable-autonomous-offerings/tree/main/notebooks/tsc}}.

\subsection{Learning Service Performance}
\label{subsec:learning}

The first step trains, for each service $s_i$, a probabilistic model of the execution time $Y_i$ for processing an item.
%
Two constraints apply: first, the execution-time distribution has a different shape across services (e.g., non-linearity or different polynomial degrees)~\cite{sedlak_multi-dimensional_2026}, and second, given the data sparsity, predictions must consider the degree of inter- or extrapolation from existing data.
Gaussian Processes (GPs) satisfy both constraints: they are non-parametric, do not impose any structure on the learned function, and quantify prediction uncertainty.



Per service we train two GPs from its dataset $\mathcal{D}_i$: one for the mean execution time of items, and one for its spread. Recall that $\mathcal{D}_i$ stores aggregate statistics (sample mean and spread per run) rather than per-item execution times, which drastically reduces the number of training points and the complexity of GP fitting. Still, it requires two single-output GPs to model both target statistics and separate epistemic from aleatoric uncertainty.
For any config $x_i$ and load $\lambda$ (including ranges outside the training data), the GPs provide three quantities:
\begin{itemize}
    \item $\hat{m}_i(x_i)$---the predicted mean execution time;
    \item $\sigma_{\mathrm{ep},i}(x_i)$---the \emph{epistemic uncertainty} around the predicted mean execution time, which is high under scarce coverage and shrinks with additional observations; and
    \item $\sigma_{\mathrm{al},i}(x_i)$---the \emph{aleatoric uncertainty} measures the scatter of execution times of single items around the mean; it is induced by randomness in the execution-time distribution, and hence, does not shrink with more observations.
\end{itemize}
%
For the remainder of this section, we omit the argument $x_i$ where it is clear from the context.



\vspace{3pt}
\noindent
\textbf{Implementation.}
Each service's performance model is implemented through an exact GP in scikit-learn~\cite{pedregosa_scikit-learn_2018} with a scaled Mat\'ern-5/2 kernel, one length scale per input, and an additive white-noise term.
The epistemic uncertainty, and with it the confidence $\gamma$, is therefore a Bayesian-credible level under the fitted kernel and hyperparameters, not a frequentist guarantee; Section~\ref{subsec:experiment-b1} tests it empirically, Section~\ref{sec:discussion} discusses it. 

\subsection{Modeling Queueing Dynamics}
\label{subsec:queuing-dynamics}

The second step models the queueing dynamics of each service $s_i$ from its learned execution-time model and the external arrival process. The exact waiting-time distribution of a general $G/G/c$ queue has no closed-form solution, therefore we derive a conservative upper bound in the transform domain. 
Specifically, for each service $s_i$, we combine its transformed execution-time distribution with the Laplace transform of the inter-arrival gaps $T$ to extract the queue decay rate $\theta_i^*$.

\vspace{3pt}
\noindent
\textbf{Pessimistic Execution-Time Model.}
Unlike per-item aleatoric scatter ($\sigma_{\mathrm{al},i}$), epistemic model error ($\sigma_{\mathrm{ep},i}$) is systematic and accumulates across every item. We shift the predicted mean $\hat{m}_i$ upwards by its epistemic margin and keep only the aleatoric variance per item in our pessimistic model $Y^{+}_i$:
\begin{equation}
    m_i^{+} = \hat{m}_i + z_\gamma\, \sigma_{\mathrm{ep},i}, \qquad Y^+_i \sim \mathcal{N}\!\left(m_i^{+},\, \sigma_{\mathrm{al},i}^2\right),
    \label{eq:belief}
\end{equation}
where $z_\gamma$ is the $\gamma$-quantile of the standard normal distribution (e.g., $z_\gamma \approx 1.64$ for $\gamma = 0.95$). The true mean $m_i$ lies below the conservative $m_i^{+}$ with probability $\gamma$ per service (extended to the full service composition in Section~\ref{subsec:composition}).

\vspace{3pt}
\noindent
\textbf{Execution-Time MGF.}
To capture the upper-tail behavior of $Y_i$ while turning intractable queueing convolutions into simple products, we represent the execution time through its Moment-Generating Function (MGF), $M_i(\theta) = \mathbb{E}[e^{\theta Y^+_i}]$, which weighs extreme execution times exponentially according to a candidate decay rate $\theta > 0$ (in $1/$s). Under Assumption~\ref{asm:gaussian-execution-times}, the Gaussian MGF is an upper bound for our $M_i(\theta)$:
\begin{equation}
    M_i(\theta) \le \exp\!\left(\theta m_i^{+} + \frac{\theta^2}{2} \sigma_{\mathrm{al},i}^2\right),
    \label{eq:service-mgf}
\end{equation}
which holds with equality under our Gaussian belief.

\vspace{3pt}
\noindent
\textbf{Stability Function and Decay Rate.}
External arrivals enter via the Laplace transform $\mathbb{E}[e^{-\theta T}]$ of the inter-arrival gaps $T$ (Assumption~\ref{asm:renewal-arrivals}). Under cyclic assignment across $c_i$ workers (Assumption~\ref{asm:multi-server}), each worker sees gaps equal to the sum of $c_i$ external gaps, giving the stability function:
\begin{equation}
\label{eq:load}
    \phi_i(\theta) = M_i(\theta) \times \mathbb{E} \bigl[e^{-\theta T}\bigr]^{c_i}.
\end{equation}

Any finite latency bound requires $\phi_i(\theta) < 1$, which ensures that the queue stays stable. Per service $s_i$, the largest $\theta$ that fulfills $\phi_i(\theta) < 1$ is called the \emph{decay rate} $\theta_i^*$ (in $1/\text{s}$), defined as $\theta_i^* = \sup\{\theta > 0 : \phi_i(\theta) < 1\}$; if no candidate rate fulfills this, the composition has no finite bound according to \textit{Pegasus}. Intuitively, $\theta_i^*$ governs how fast the waiting-time tail decays: it shrinks under higher arrival rates and burstier arrivals; it grows under lower execution-time mean and variance.
%

\vspace{3pt}
\noindent
\textbf{Implementation.}
\textit{Pegasus} implements Poisson, gamma, and jittered periodic arrivals via their Laplace transforms, and evaluates candidate decay rates $\theta$ on a $4000$-point logarithmic grid over $[0.1, 10^5]$\,s$^{-1}$. This search yields the decay rate $\theta_i^*$ through grid search within milliseconds (cf. Section~\ref{subsec:ex-chain-depth}).

\subsection{Composing Bounds for Unseen Applications}
\label{subsec:composition}

The third step composes the service models into a performance bound $d_S(\mathbf{x}, \epsilon, \gamma)$ of the entire application $S$. 

\vspace{3pt}
\noindent
\textbf{Service Bound.}
\textit{Pegasus} bounds each service $s_i$ independently, using the pessimistic execution-time model $Y^{+}_i$ and the external arrival process (Assumption~\ref{asm:internal-arrivals}).
At every service, an item's waiting time $Q_i$ is the largest backlog left behind by preceding items. By Kingman's exponential bound~\cite{kingman_martingale_1964}, this backlog has an exponentially decaying tail for any waiting threshold $w \geq 0$ (in s):
\begin{equation}
    \mathbb{P}(Q_i > w) \le e^{-\theta_i^* w}.
    \label{eq:kingman}
\end{equation}
Since $Q_i$ depends only on earlier items, it is independent of the item's own execution time $Y_i$. For total service latency $W_i = Q_i + Y_i$, this independence lets us condition on $Y_i$ in $\mathbb{P}(Q_i > d - Y_i \mid Y_i)$ and integrate Kingman's bound over the Gaussian distribution of Eq.~\eqref{eq:belief}, bounding $W_i$ in closed form:
\begin{multline}
    \mathbb{P}\left(W_i > d\right) \le \bar{\Phi}\!\left(\frac{d - m_i^{+}}{\sigma_{\mathrm{al},i}}\right) \\
    + e^{-\theta_i^{*} (d - m_i^{+}) + \frac{1}{2} (\theta_i^{*} \sigma_{\mathrm{al},i})^2}\; \Phi\!\left(\frac{d - m_i^{+} - \theta_i^{*} \sigma_{\mathrm{al},i}^2}{\sigma_{\mathrm{al},i}}\right),
    \label{eq:latency-tail}
\end{multline}
where $\Phi$ is the standard normal CDF and $\bar{\Phi} = 1 - \Phi$. The first term of Eq.~\eqref{eq:latency-tail} accounts for execution time exceeding $d$, while the second term adds waiting time. The \emph{service bound} $d_i(\epsilon)$ is the smallest latency threshold $d$ for which the right-hand side of Eq.~\eqref{eq:latency-tail} is at most $\epsilon$. The right-hand side decreases strictly in $d$, hence, bisection can find the tightest bound.

\vspace{3pt}
\noindent
\textbf{Composition.}
An item exceeds the sum of the service bounds only if it exceeds at least one of them. Bounding every service at {$\epsilon / K$} and adding the handover time {$\eta$} per hop therefore gives the composite PPG as
%
\begin{equation}
    d_S(\epsilon, \gamma) = \sum_{i=1}^{K} d_i\!\left(\frac{\epsilon}{K}\right) + (K-1)\,\eta,
    \label{eq:union}
\end{equation}
which holds for any dependence between the services, e.g., when a large video frame is slow at every service. Benchmarks of isolated services never observe any handover, so we take $\eta$ as a platform constant (Assumption~\ref{asm:handover}), estimated from the testbed (Section~\ref{sec:evaluation}).
If the handover is random, the probability that a hop exceeds $\eta$ adds to $\epsilon$ (Appendix~\ref{apx:proofs}).

\vspace{3pt}
\noindent
\textbf{Confidence.}
The composite PPG $d_S(\mathbf{x}, \epsilon, \gamma)$ only fails if at least one service's true mean $m_i$ exceeds its pessimistic mean $m_i^{+}$. 
Applying a union bound across all $K$ services---again without assuming independence between service prediction errors---yields the overall confidence guarantee:
\begin{equation}
    \mathbb{P}\Bigl(\mathbb{P}\bigl(D_S > d_S(\mathbf{x}, \epsilon, \gamma) \,\big|\, \mathbf{m}^{+}\bigr) \le \epsilon\Bigr) \ge 1 - K(1-\gamma),
    \label{eq:confidence}
\end{equation}
where $\mathbf{m}^{+} = (m_1^{+}, \dots, m_K^{+})$. The outer probability reflects the GP's posterior belief over the true means; the inner probability tracks item arrivals and execution times. 
In practice, this union bound often holds regardless: if one service's mean is slightly underestimated, the slack accumulated across the remaining services typically absorbs the error, as we verify experimentally on held-out compositions in Section~\ref{subsec:experiment-b1}.

\vspace{3pt}
\noindent
\textbf{Generality.}
The Gaussian model of $Y_i$ in Eq.~\eqref{eq:belief} supports a tighter bound via Eq.~\eqref{eq:latency-tail}. More generally, for any light-tailed execution time (e.g., bounded, exponential, or gamma) with a finite MGF $M_i(\theta)$ at some $\theta > 0$, any $\theta$ satisfying $\phi_i(\theta) \le 1$ allows bounding the latency tail by $\mathbb{P}(W_i > d) \le e^{-\theta d} M_i(\theta)$ (Proposition~\ref{prop:light-tail}, Appendix~\ref{apx:proofs}). Although looser than Eq.~\eqref{eq:latency-tail}, this bound inverts directly in closed form as $d_i(\alpha_i) = (\log M_i(\theta) - \log \alpha_i)/\theta$ without requiring bisection or a Gaussian assumption (Proposition~\ref{prop:percentile}, Appendix~\ref{apx:proofs}).

\vspace{3pt}
\noindent
\textbf{Implementation.}
{\textit{Pegasus}} extracts the decay rate $\theta_i^*$ as the largest grid value with {$\phi_i(\theta) \le 1$} and finds {$d_i(\epsilon)$} by bisection on {Eq.~\eqref{eq:latency-tail}};
both steps can only err on the safe side. The PPG is a closed-form expression that needs neither simulation nor sampling, and its computation cost grows linearly in {$K$}.


\section{Evaluation}
\label{sec:evaluation}


This section evaluates \textit{Pegasus} on 15 unseen applications, using only benchmarks of their isolated services. We complement this through experiments that infer and optimize performance guarantees for different scenarios and SLOs.

\subsection{Experimental Setup}
To answer the two research questions (cf. Section~\ref{sec:motivation}), we require representative service compositions, a testbed for benchmarking individual services, as well as full compositions, and lastly, baselines to evaluate the utility of our approach, according to key performance metrics. 



\vspace{3pt}
\noindent
\textbf{Service Generation.} Customers request applications from various categories (e.g., audio or lidar processing), so we evaluate \textit{Pegasus} across three of them. To ensure a minimum and standardized level of operation among applications, every service builds on an abstract service implementation~\cite{sedlak_multi-dimensional_2026}. This provides basic functionalities for multi-worker processing ($c$), queuing, and monitoring of data $\mathcal{D}_i$; the abstract implementation also exposes $\kappa_i$ configuration knobs through an API. Given a reference implementation, e.g., ``object detection according to~\cite{zhang_live_2017}'', we use an LLM for inserting a target functionality (worker initialization and processing steps) into this wire-frame. Appendix~\ref{apx:generator} provides further details on this service generator; the project repo is publicly available\footnote{\url{https://github.com/Gravarica/PRISM}}.

\vspace{3pt}
\noindent
\textbf{Applications.}
Each of the three \textit{application categories} (Audio, Lidar, Vision) has its own pool of 7--8 services, from which we build 15 compositions of $K=[3,6]$ services (Table~\ref{tab:applications} gives an outline; Appendix~\ref{apx:services} the details). Every service has a counterpart in a published stream processing pipeline (passed to the service generator): video analytics~\cite{zhang_live_2017,jiang_chameleon_2018,romero_llama_2021}, point-cloud perception for autonomous driving~\cite{kato_autoware_2018,rusu_3d_2011}, or a speech recognition library~\cite{povey_kaldi_2011} (Table~\ref{tab:apx-services}). The expensive services run pretrained models (YOLOv10, YuNet, Vosk) on real recordings (KITTI, LibriSpeech). All services in a composition share \textit{one global data quality knob} $\in \kappa$; for example, in the \textit{V1} Vision composition, every service processes video frames using the exact same frame height (160--640 px).

\begin{table}[t]
    \vspace{-15pt}
    \centering
    \caption{Applications and their service compositions. Compositions share one data quality knob.
    \textbf{Bold}: the service with the largest share of the processing time. $K$: number of services; $P_{95}$: measured end-to-end latency, median over all runs (min--max). Appendix~\ref{apx:services} describes every service. Cov.: share of ground truth runs below the pessimistic mean.}
    \label{tab:applications}
    \footnotesize
    \setlength{\tabcolsep}{3pt}
    \begin{tabular}{@{}l l c | l c@{}}
        \toprule
        {ID} & {Composition} & {$K$} & {$P_{95}$ [ms]} & {Cov.} \\
        \midrule
        \multicolumn{5}{@{}l}{\textit{Audio}; data quality: clip length, range: 2--12\,seconds} \\
        A1 & resample$\to$\textbf{denoise}$\to$MFCC & 3 & 70 (20--160) & .88 \\
        A2 & \textbf{denoise}$\to$voicedetect$\to$encode & 3 & 90 (30--180) & .95 \\
        A3 & resample$\to$voicedetect$\to$\textbf{pitch}$\to$encode & 4 & 90 (30--190) & .92 \\
        A4 & denoise$\to$voicedetect$\to$\textbf{transcribe} & 3 & 2110 (910--5480) & .97 \\
        A5 & resample$\to$pitch$\to$MFCC$\to$\textbf{transc.}$\to$encode & 5 & 2020 (750--4410) & .99 \\
        \midrule
        \multicolumn{5}{@{}l}{\textit{Lidar}; data quality: max.\ KITTI distance, range: 6--40\,meters} \\
        L1 & voxel$\to$\textbf{ground}$\to$cluster & 3 & 150 (30--200) & .94 \\
        L2 & \textbf{ground}$\to$normals$\to$encode & 3 & 150 (30--250) & .93 \\
        L3 & voxel$\to$\textbf{register}$\to$birdview & 3 & 100 (10--210) & .80 \\
        L4 & \textbf{ground}$\to$cluster$\to$birdview$\to$encode & 4 & 160 (40--230) & .84 \\
        L5 & voxel$\to$\textbf{normals}$\to$register$\to$cluster$\to$encode & 5 & 180 (20--340) & .88 \\
        \midrule
        \multicolumn{5}{@{}l}{\textit{Vision}; data quality: video frame height, range: 160--640\,pixels} \\
        V1 & \textbf{object}$\to$transform$\to$compress & 3 & 240 (30--1110) & .94 \\
        V2 & \textbf{face}$\to$transform$\to$edge & 3 & 120 (20--780) & .90 \\
        V3 & denoise$\to$\textbf{object}$\to$face$\to$compress & 4 & 260 (30--1310) & .93 \\
        V4 & \textbf{transform}$\to$denoise$\to$motion$\to$QR$\to$edge & 5 & 100 (30--230) & .92 \\
        V5 & motion$\to$QR$\to$\textbf{object}$\to$face$\to$edge$\to$compress & 6 & 280 (40--1550) & .93 \\
        \bottomrule
    \end{tabular}
    \vspace{-10pt}
\end{table}

\vspace{3pt}
\noindent
\textbf{Testbed.} Services are executed on one host, equipped with an AMD Ryzen 9 7950X and 128\,GB RAM. Each service worker (i.e., a Python process) consumes by default up to 1 CPU core. To fulfill Assumption~\ref{asm:performance-isolation}, we must avoid any CPU throttling; we achieve this by slightly over-provisioning the resources and allocating an additional half core ($0.5$) for every service.

\vspace{3pt}
\noindent
\textbf{Training Data (Isolated Benchmarks).} \textit{Pegasus} and the baseline methods use isolated service benchmarks for training per-service performance models.
We collect 200 training runs per service, where each run applies a randomly sampled service configuration  $\kappa \sim \mathcal{U}(q_{\text{min}}, q_{\text{max}})$ from the possible data quality range $[q_{\text{min}},\,q_{\text{max}}]$ in Table~\ref{tab:applications}. Each run uses $c=[1,4]$ workers, a Poisson arrival process ($C_a^2 =1$), and a load that keeps utilization between $\rho=[0.1,1.0]$.
Every benchmarking run lasts 1 minute, excluding an additional 10s period for startup, and reports the training data $\mathcal{D}_i$ (i.e., mean execution time and variance under the configuration and load level).


\vspace{3pt}
\noindent
\textbf{Ground Truth (Service Compositions).} 
Measuring the true end-to-end latency for a service composition requires deploying and wiring all its services. For every service composition from Table~\ref{tab:applications}, we measure 150 runs of 1 minute duration each. Again, we randomly draw one global \textit{data quality} level for a composition. For every application, we use Poisson arrivals and set the arriving load so that the slowest service (i.e., longest execution time) is 50\% utilized ($\rho_{\text{max}}=0.5$); Experiment~\ref{subsec:ex-varying-load} evaluates other arrival processes. As for the training data, each service uses $c=[1,4]$ workers.

\vspace{3pt}
\noindent
\textbf{Baselines.}
We compare \textit{Pegasus} against five baseline methods, three of them already being known from Section~\ref{sec:motivation}. Like \textit{Pegasus}, every baseline is trained only on benchmarks of individual services, never on a run of the evaluated composition $S$. The ground truth is the measured $(1-\epsilon)$ quantile of the end-to-end latency across $S$, i.e., the true $P_{95}$ latency.
\begin{itemize}
    \item \textbf{No queueing (\textit{GP Sum}):} per service, a GP predicts the execution time from the configuration; the end-to-end latency is the $(1-\epsilon)$ quantile of their sum.
    GP regressors are common performance models of configurable systems~\cite{alipourfard_cherrypick_2017,fu_use_2021,liang_modular_2023}; summing their per-service predictions is the most direct way to compose their performance without data of the composition.


    \item \textbf{Queueing formula (\textit{GP Queue}):} the same GP predictions enter the Allen--Cunneen approximation of the mean waiting time in a G/G/$c$ queue~\cite{allen_probability_1990}, which reduces to Kingman's formula~\cite{kingman_single_1961} for one worker, with an exponential waiting-time tail~\cite{harchol2013performance}; the per-service $(1-\epsilon)$ quantiles are added. \textit{GP Queue} accounts for queueing, but it is an approximation, not a bound, and it uses GP predictions without a margin for epistemic uncertainty.

    \item \textbf{Learned quantiles (\textit{Quantile Union}, \textit{Conformal}):}
    the same GPs are used to predict every service's $(1-\epsilon/K)$ latency quantile;
    in \textit{Quantile Union}, the $K$ predictions are added as a union bound. \textit{Conformal} additionally multiplies each prediction by a split-conformal correction factor calibrated on held-out training configurations~\cite{vovk_conformal_2020}.
    Both baselines learn the waiting time directly from benchmarks, instead of deriving it from the arrival process, like \textit{Pegasus}. Hence, their predictions do not consider different arrival variabilities $C_a^2$, so they always assume arrivals like those in the benchmarks (i.e., Poisson).


    \item \textbf{Modular inference graph (\textit{Fluxion}):}
    \textit{Fluxion}~\cite{liang_modular_2023} composes per-service latency models (also GPs) along the application topology, predicting each service's latency quantile (including queuing) from its local configuration and its predecessor's predicted latency. This approach requires end-to-end training samples from an entire deployed application; hence, \textit{Fluxion} can only be applied in Section~\ref{subsubsec:fine-tuning} (Fig.~\ref{fig:results-c1}), where this is provided.
\end{itemize}


As a reference, an \textit{Oracle} adds the \textit{measured} $(1-\epsilon/K)$ latency quantiles of the services inside the composition. The \textit{Oracle} uses the ground truth and is not a competitor; it shows the tightest result any union bound over services can reach.

\vspace{5pt}
\noindent
\textbf{Performance Metrics.}
We evaluate the performance of \textit{Pegasus} and the baseline methods according to three key metrics: 
\begin{itemize}
    \item \textit{\textbf{tightness}} of the latency bound, which we compute as the predicted $P_{95}$ latency divided by the measured $P_{95}$. The \textit{tightness} should have a slight slack; below $1\times$, the SLO is violated, while above, resources are wasted. 
    %
    \item \textit{\textbf{validity}} of the latency bound, which measures how reliably the bound holds: across all seeds, we compute the share of runs whose measured $P_{95}$ satisfies the predicted bound. A bound \emph{holds} if this share reaches at least $\gamma = 95\%$ under every seed; otherwise, it \emph{does not hold}.
    \item \textit{\textbf{complexity}} of providing the latency bound, which we measure through two splits: the time required for training the per-service performance models, and the time for inferring a latency bound for a target composition.
\end{itemize}


Following standard practice in tail-latency evaluation and uncertainty calibration~\cite{liang_modular_2023,vovk_conformal_2020}, we set the confidence level to $\gamma = 0.95$ and target the $P_{95}$ latency ($\epsilon = 0.05$).

\subsection{Base Case}
\label{subsec:experiment-b1}


\label{subsec:eval-base}

We analyze the tightness and validity of end-to-end latency bounds across different methods, for which we use the 15 application instances presented. We randomly draw 50 benchmarking runs per service (with ten seeds), which presents the available training data; \textit{Pegasus}, among other methods, uses this data for fitting the performance predictor (the GP). For every composition and its services, we also track whether the measured mean execution time lies below the pessimistic mean $m_i^{+}$ at $\gamma = 0.95$, which shows whether $\gamma$ is calibrated.

\begin{figure}[t]
    \centering
    \includegraphics[width=0.98\linewidth]{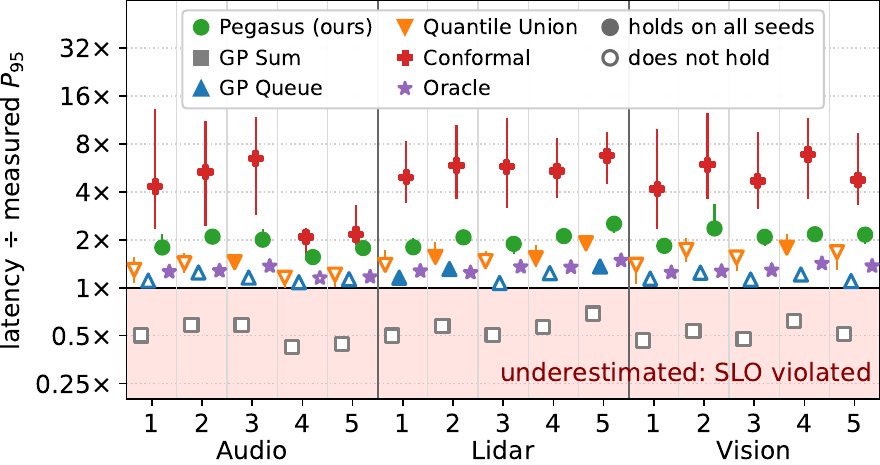}
    \caption{\textit{Pegasus} gives performance guarantees that hold for all evaluated service compositions (audio, lidar, vision). Compare to \textit{Conformal}, the only reliable baseline guarantee, \textit{Pegasus} is on average $2.5 \times$ tighter. 
    }
    \label{fig:results-b1}
    \vspace{-10pt}
\end{figure}

\paragraph*{\textbf{Result}}
\textbf{\textit{Pegasus} guarantees hold for all deployed compositions and configurations.}
Fig.~\ref{fig:results-b1} shows that \textit{Pegasus} holds on all 15 applications at a median tightness of $1.97\times$; \textit{Quantile Union} holds on 5 evaluated applications ($1.46\times$). \textit{GP Sum} fails to provide a guarantee for any applications, since it ignores queuing; \textit{GP Queue} ignores the epistemic uncertainty and holds on only 3 of 15 applications (1.17$\times$). \textit{Conformal} holds on all at 4.94$\times$.
\textbf{Target $\mathbf{\gamma}$ is slightly overstated per service.}
Table~\ref{tab:applications} (Cov.) shows that, across the compositions, the pessimistic mean $m_i^{+}$ covers an overall of 0.92 of the runs at $\gamma = 0.95$. The lowest values were reported for L3 and L4 (0.80, 0.84), indicating potential GP errors for non-linear point-cloud tasks that require another correction.
%

\subsection{Model Training and Bound Calibration}

\subsubsection{Varying Evidence per Service}

Benchmarking is costly, therefore we analyze the accuracy gain of additional training runs on the services' execution-time models (the GPs), which is expected to improve the tightness and validity of \textit{Pegasus} guarantees. We analyze the \textit{V3} application (cf. Table~\ref{tab:applications}) and train each service's GPs with 3 to 200 runs, with samples drawn using 10 seeds. The GP models are then used to bound the performance of the ground truth deployments. 

\begin{figure}[t]
    \vspace{-16pt}
    \centering
    \subfloat[Execution time and uncertainty]
    {\includegraphics[height=0.531\linewidth]{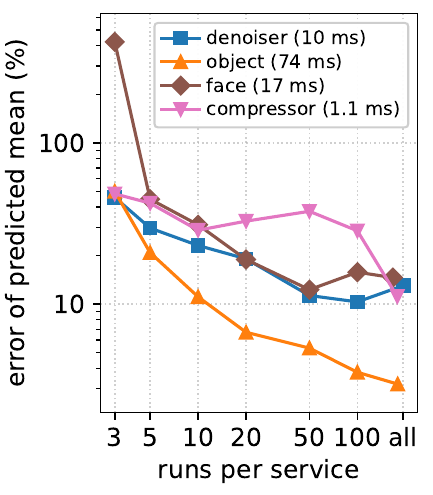}
    \label{fig:results-b2a}}
    \hfill
    \subfloat[Impact on bound per service]
    {\includegraphics[height=0.531\linewidth]{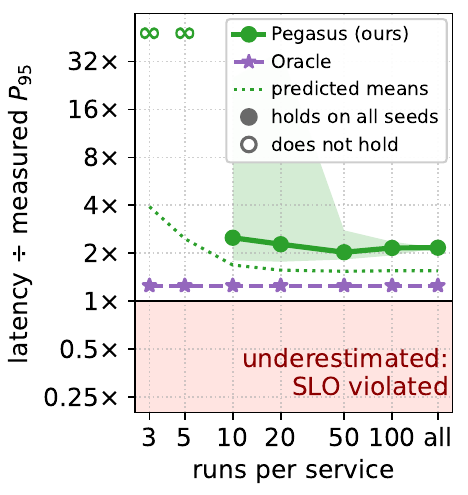}
    \label{fig:results-b2b}}
    \caption{\textit{Pegasus} requires roughly 50 individual benchmarks per service to provide an accurate guarantee for the \textit{V3} composition. Left: the prediction error per service gradually declines and converges with more training runs. The \textit{object detector} service contributes the most ($\sim 74\;$ms) to the latency. Right: initially, the \textit{Pegasus} bound is loose under some seeds (up to $32\times$ at 10 runs); after 50 runs, no seed exceeds $3\times$ anymore. The sum of \textit{predicted means} $\hat{m}_i$ is extracted from the same GP models without uncertainty.}
    \label{fig:results-b2}
    \vspace{-10pt}
\end{figure}

\paragraph*{\textbf{Result}}
\textbf{Fifty benchmarks per service suffice to obtain a reliable guarantee. }
Fig.~\ref{fig:results-b2a} shows the prediction errors on service execution time for each service in \textit{V3}, whereas Fig.~\ref{fig:results-b2b} shows the respective \textit{Pegasus} guarantees when bounding the performance according to these models; additionally, Fig.~\ref{fig:results-gp-denoiser} visualizes the GP for one trained service (\textit{denoiser}). With increasing benchmark runs, two factors set in: (1) the prediction models become increasingly accurate as all service errors converge to $3\%$ to $15\%$; the sum of \textit{predicted means} $\hat{m}_i$ gives the absolute difference between the GP's prediction (without uncertainty) and the measured execution times. 
Also, (2) the GP's uncertainty decreases as the configuration space gets increasingly covered.
At 3 and 5 runs, the \textit{Pegasus} bounds are infinite due to epistemic uncertainty; after 10 runs, \textit{Pegasus} produces finite guarantees, but with large slack (up to $32\times$) in some seeds, and at 50 runs, no seed is $>3\times$ anymore.

\vspace{5pt}
\subsubsection{Calibrating Bounds with End-to-End Samples}
\label{subsubsec:fine-tuning}


\textit{Pegasus} allows service providers to bound end-to-end application performance without end-to-end benchmarks. However, as soon as end-to-end benchmarks become available, it should be possible to integrate them into the guarantee, ideally tightening the bound. To that end, we split the 150 runs from the ground truth of \textit{V1} into 100 training runs and 50 test runs. Using up to $n=100$ training runs, we correct \textit{Pegasus} according to a split-conformal factor by multiplying its bound by the $\lceil (n+1)\gamma \rceil$-th smallest ratio of measured to predicted $P_{95}$ latencies. Under $\gamma=0.95$, this factor requires $n \geq 20$ samples. We construct two \textit{Pegasus} guarantees: \textit{pretrained} uses existing GPs and up to 100 end-to-end calibration samples, whereas \textit{blank} uses the first 50 end-to-end samples to train its GPs from scratch, and the remaining 50 samples for calibration. The blank \textit{Pegasus} version thus uses the exact same training data as \textit{Fluxion}. 

\begin{figure}[t]
    \vspace{-10pt}
    \centering
    \begin{minipage}[t]{0.485\linewidth}
        \centering
        \includegraphics[width=\linewidth]{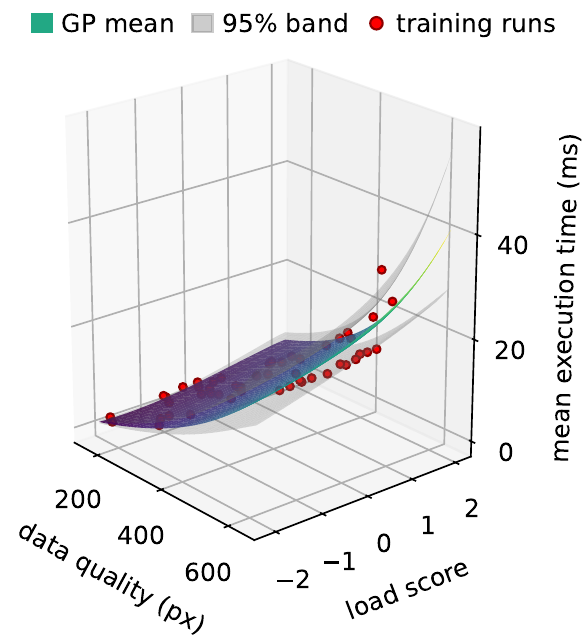}
        \caption{GP for \textit{denoiser} service; 50 training samples from isolated benchmarks. \textit{load score} combines worker count $c$ and utilization $\rho$ in one axis.}
        \label{fig:results-gp-denoiser}
    \end{minipage}
    \hfill
    \begin{minipage}[t]{0.485\linewidth}
        \centering
        \includegraphics[width=\linewidth]{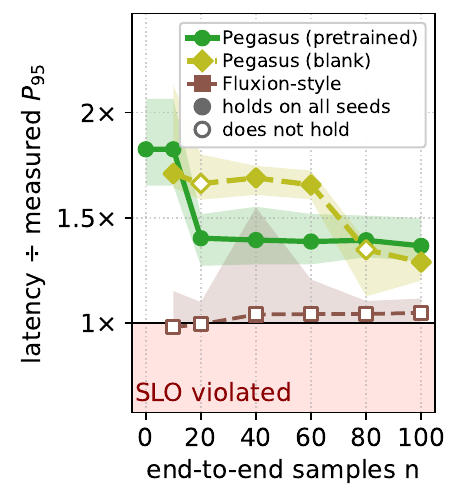}
        \caption{\textit{Pegasus} improves its tightness by correcting the slack according to a split conformal factor, using up to 100 end-to-end samples of \textit{V1}.}
        \label{fig:results-c1}
    \end{minipage}
    \vspace{-10pt}
\end{figure}

\paragraph*{\textbf{Result}}
\textbf{End-to-end samples tighten Pegasus without breaking it.} Fig.~\ref{fig:results-c1} shows that \textit{Pegasus (pretrained)} holds for every $n$.
From $n = 20$, the calibration takes effect: at $n = 100$, it tightens from $1.83\times$ to $1.37\times$. \textit{Pegasus (blank)} holds on four of the six evaluated $n$ and reaches $1.29\times$ at $n = 100$. The \textit{Fluxion}-style model does not hold at any $n$.


\subsection{Extrapolating Configurations (Busier, Larger, and Better)}

\subsubsection{Varying Load and Arrival Pattern}
\label{subsec:ex-varying-load}

Waiting time changes drastically according to the assumed arrival process, performance guarantees must hold regardless. We perform two separate experiments for the $V1$ application. First, we use a Poisson arrival process and evaluate the utilization of the busiest service $\rho_{\text{max}}$ between $[0.1,1.0]$ (i.e., from low to complete saturation of the slowest service). Second, we use a stable $\rho_{\text{max}} = 0.5$ and evaluate the variation of gamma-distributed gaps ($C_a^2$) between $[0,4]$. Both experiments capture 100 runs for each value of $\rho_{\text{max}}$ and $C_a^2$; again, every run draws a random number of $c=[1,4]$ workers per service, and the data quality $\kappa$ from $[160, 640]$. We compare this ground truth with the bounds from the evaluated methods. 

\begin{figure}[t]
    \vspace{-10pt}
    \centering
    \subfloat[Low to high service utilization]
    {\includegraphics[height=0.531\linewidth]{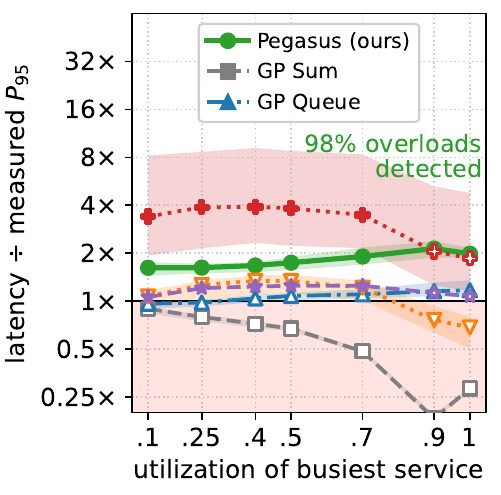}
    \label{fig:results-b4a}}
    \hfill
    \subfloat[Periodic to cluttered arrivals]
    {\includegraphics[height=0.531\linewidth]{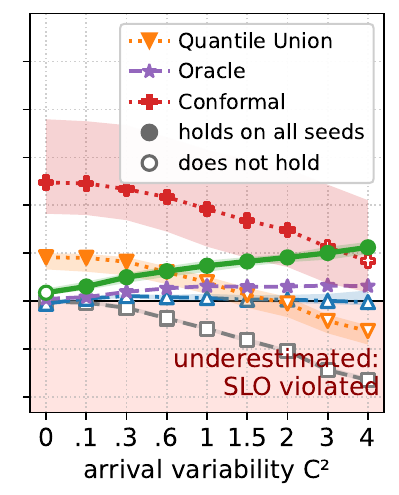}
    \label{fig:results-b4b}}
    \caption{\textit{Pegasus} holds its guarantees under increasing load and for every arrival process except strictly periodic arrivals ($C_a^2=0$); \textit{V1} composition.
Left: the utilization of the slowest service (\textit{detector}) increases until its queue grows without limit in some runs; tightness and validity computed on the sustained runs with a finite bound; Pegasus correctly flagged 98\% of overloaded runs at $\rho_{\text{max}}=1$.
Right: the arrival variability increases; $0<C_a^2<1$ is periodic arrival with jitter, $C_a^2=1$ Poisson, and $C_a^2>1$ increasingly bursty.}
    \label{fig:results-b4}
    \vspace{-10pt}
\end{figure}

\paragraph*{\textbf{Result}}
\textbf{Pegasus guarantees are reliable at any load. }
%
%
Fig.~\ref{fig:results-b4a} shows that \textit{Pegasus} holds at every utilization: 1.6--1.9$\times$ for $\rho_{\text{max}}\leq0.7$ and about $2\times$ at $\rho_{\text{max}}\in\{0.9,1\}$.
Intuitively, it should not be possible to bound the latency at $\rho_{\text{max}}=1$; still, the target utilization $\rho_{\text{max}}$ is translated to the arrival rate $\lambda$ according to a short probe, and hence, technically permits values that give $\phi_i <1$. In fact, only 44 of 100 deployed runs were overloaded at $\rho_{\text{max}}=1$.
\textit{Pegasus} gives an infinite bound for 69 of these 100 runs, which includes 43 of the 44 overloaded runs (98\% recall, 62\% precision).
The reported tightness and validity are computed on the runs that the testbed sustained, and for which a method gives a finite bound.



\textbf{Pegasus guarantees hold across various arrivals. } 
Fig.~\ref{fig:results-b4b} shows that Pegasus holds for every $C_a^2 >0$, from 1.25$\times$ at $C_a^2=0.1$, up to 2.18$\times$ at $C_a^2=4$. At $C_a^2=0$, \textit{Pegasus} fails because it assumes perfectly periodic arrivals when bounding every service according to the external arrival process. However, some services (e.g., \textit{detector} in \textit{V1}) produce slightly bunched departures, causing waiting times at downstream services. This could be resolved by comparing the departure variability in the service benchmarks with the targeted external arrival process, and bounding services according to the larger value.
Among the baselines, remember that \textit{Quantile Union} and \textit{Conformal} always assume Poisson arrivals; hence, they are overly loose with $C_a^2<1$, and unreliable with $C_a^2>1$. More specifically, \textit{Quantile Union} fails on all arrivals, and \textit{Conformal} fails for $C_a^2>2$. \textit{GP Queue} never holds.



\vspace{3pt}
\subsubsection{Varying Application Depth}
\label{subsec:ex-chain-depth}

To evaluate scalability, we create increasingly larger map-reduce applications from the Vision services in Table~\ref{tab:applications}: \textit{object} and \textit{face detector} as leaf nodes, and \textit{transformers} as parent nodes, performing fan-in operations on processed video frames. The number of deployed services grows exponentially: at height $h=6$, the application tree contains a total number of $(2^6 -1) = 63$ services.
We set utilization to $\rho_{\text{max}}=0.5$ of the slowest service (object detector), use $c=1$ worker per service, and capture 50 runs across randomly drawn configurations. 
Each method bounds all leaf-to-root paths (i.e., up to 32 paths for the leaf nodes at $h=6$) and reports the maximum expected latency bound, which we compare against the true deployment.
Additionally, we capture the training and inference time per service. The map-reduce application repeats three services, so it would be logical to cache and reuse GPs; regardless, we train GPs independently to analyze worst-case complexity.

\begin{figure}[t]
    \vspace{-10pt}
    \centering
    \subfloat[Increasingly larger applications]{\includegraphics[width=0.64\linewidth]{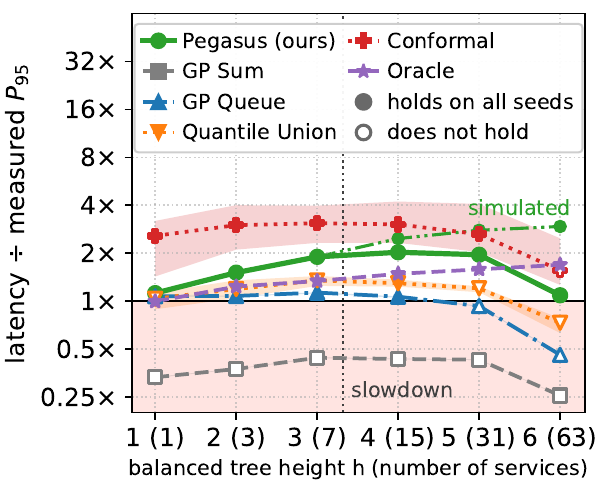}
    \label{fig:results-b3a}}
    \hfill
    \subfloat[GP prediction errors]{\includegraphics[width=0.33\linewidth]{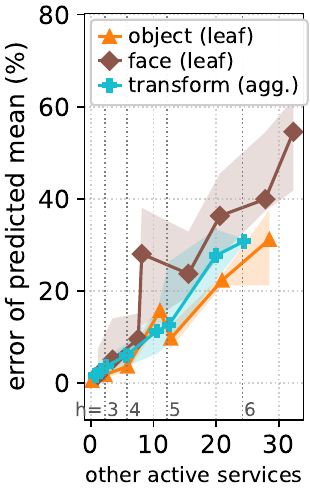}
    \label{fig:results-b3b}}
    \caption{\textit{Pegasus} slightly loses tightness across increasingly larger map-reduce application. Left: From $h=4$ (15 services) on, the services start to throttle because host resources (16 cores) are saturated. Right: the GPs predicted execution time is inaccurate with more active services. 
    We report \textit{Pegasus} theoretical tightness for a ground truth where no service would be throttled.
    }
    \label{fig:results-b3}
    \vspace{-10pt}
\end{figure}

\paragraph*{\textbf{Result}}
\textbf{Pegasus holds on larger applications, but loses tightness. }
Fig.~\ref{fig:results-b3a} shows that \textit{Pegasus} slightly loses tightness with $1.3\times$ at every additional level ($h\leq3$).
%
After $h\geq4$, 
the host's resources (16 cores) are exhausted and the execution (up to 63 services) starts throttling. This breaks Assumption~\ref{asm:performance-isolation} and increases the error of prediction models; Fig.~\ref{fig:results-b3b} shows how the services execution become increasingly slower; \textit{face detector} operates 55\% slower than expected at height $h=6$. Consequently, all methods lose tightness, with \textit{Pegasus} being the only method whose slack could compensate the prediction errors at $h=6$.
To analyze \textit{Pegasus} tightness despite this hardware contention, we simulate the application performance using unconstrained performance records.

\begin{figure}[t]
    \vspace{-6pt}
    \centering
    \subfloat[Training and calibration time.]
    {\includegraphics[height=0.531\linewidth]{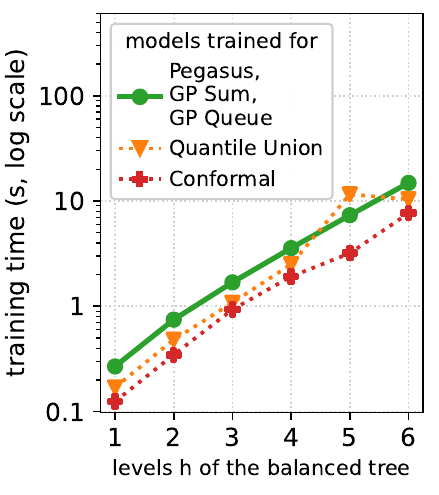}
    \label{fig:results-b3-complexity-a}}
    \hfill
    \subfloat[Performance inference time.]
    {\includegraphics[height=0.531\linewidth]{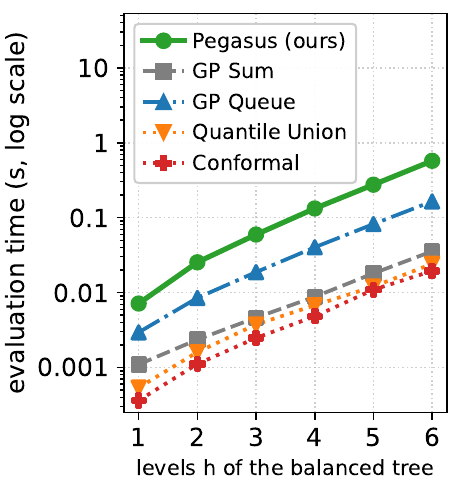}
    \label{fig:results-b3-complexity-b}}
    \caption{For an increasing numbers of services in a map-reduce application, \textit{Pegasus} bounds the performance at a cost linear in the number of services. Left: Pegasus trains up to 126 GPs at $h\leq 6$ in roughly $10\,$s. Right: \textit{Pegasus} bounds all paths (up to 32 paths from nodes to root) in roughly $870\;$ms.}
    \label{fig:results-b3-complexity}
    \vspace{-10pt}
\end{figure}

\textbf{Pegasus gives performance bounds within seconds. }
As shown in Fig.~\ref{fig:results-b3-complexity-a}, GP training takes roughly $10\;\text{s}$ for $h\leq6$. \textit{Pegasus}, in comparison to \textit{Conformal} and \textit{Quantile Union}, uses two GPs per service, and hence, trains $63 \times 2 = 126$ GPs at $h=6$. Afterwards, we use these models to infer the performance guarantees, which takes less than $1\text{s}$ at $h=6$.

\vspace{3pt}
\subsubsection{Custom Service Composition and Configuration}
\label{subsec:ex-service-optimization}

Services can be composed and configured for optimizing customer experience. Therefore, we infer deployments according to client requirements and verify whether they hold in deployment.
We evaluate 15 scenarios that provide different SLOs (i.e., thresholds for \textit{latency}, \textit{data quality}, and \textit{cost}) and functional requirements (e.g., must include \textit{detector} service). Table~\ref{tab:scenarios} presents the SLOs and inferred plans for three scenarios, Appendix~\ref{apx:scenarios} holds the details and results for all.

For each scenario, we (1) filter the available service compositions according to their provided functionality, and (2) filter their configurations according to predicted SLO fulfillment. Lastly, from the remaining service configurations, we (3) select the configuration that optimizes the remaining, unconstrained SLO dimensions.
For example, in Scenario $\# 10$ the client requested an application including an \textit{encode} service, latency $P_{95} \leq 200\; \text{ms}$, and resource costs $c \leq 10\;\text{workers}$. The unconstrained dimension is \textit{quality}, so we select the configuration with the highest \textit{quality} that fulfills all hard requirements.
%
%
The resulting applications are deployed with the inferred configurations and we capture 50 runs per scenario.

\begin{figure}[t]
    \centering
    \subfloat[Scenario \#1 (Audio)]{\includegraphics[width=0.318\linewidth]{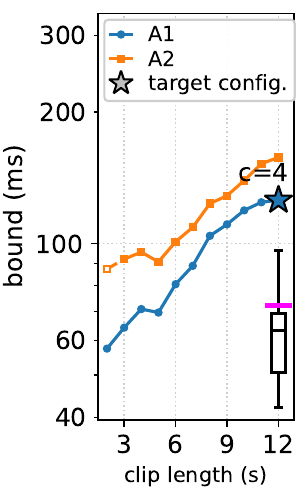}
    \label{fig:results-c2a}}
    \hfill
    \subfloat[Scenario \#10 (Lidar)]{\includegraphics[width=0.318\linewidth]{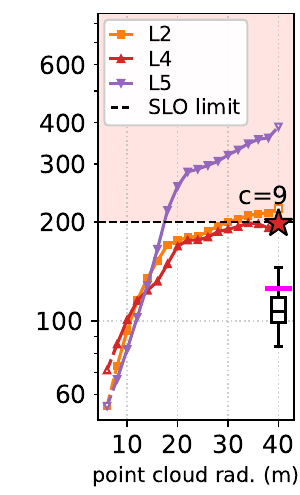}
    \label{fig:results-c2l}}
    \hfill
    \subfloat[Scenario \#13 (Vision)]{\includegraphics[width=0.318\linewidth]{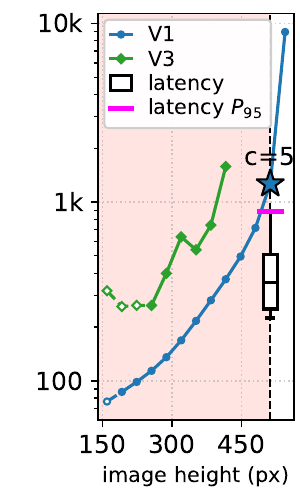}
    \label{fig:results-c2v}}
    \caption{Predicted $P_{95}$ latency bounds for three selected scenarios. Star: the selected plan (composition and configuration) with $c$ workers; box plot and magenta bar: measured latencies and their $P_{95}$ over 50 runs; red zone: SLO violated. Each star lies above its magenta bar, so the guarantee holds. The dotted extensions of the regression curves indicate extrapolation.}
    \label{fig:results-c2}
    \vspace{-10pt}
\end{figure}

\paragraph*{\textbf{Result}}
\textbf{Pegasus supports service optimization. } Fig.~\ref{fig:results-c2} shows the expected performance of the service compositions and configurations. For scenario $\#13$, \textit{V1} and \textit{V3} were permissible (Fig.~\ref{fig:results-c2v}), and \textit{V1} chosen for the better latency-quality tradeoff. Overall, \textit{Pegasus} satisfies all client requirements: in Fig.~\ref{fig:results-c2a}, the worker SLO is fulfilled ($c\leq4$) and the optimized \textit{data quality} (i.e., clip length) reaches the maximum. Also, in Fig.~\ref{fig:results-c2l}, the $P_{95}$ latency (magenta bar) is well below the SLO threshold (red zone); this would even have permitted to deploy fewer than nine workers, however, this was no optimization goal (cf. Table~\ref{tab:scenarios}).
This shows that the GP regression models serve two purposes: first, they allow bounding application performance, and second, optimizing client experience. 
%
We continue discussing the experimental results in Section~\ref{sec:discussion}.


\begin{table}[t]
    \vspace{-10pt}
    \centering
    \caption{Three selected evaluation scenarios, containing functional requirement, hard SLO thresholds, and optimization targets. Below: the selected composition and configuration.}
    \label{tab:scenarios}
    \footnotesize
    \setlength{\tabcolsep}{3pt}
    \begin{tabular}{llll}
        \toprule
        & \#1 (Audio) & \#10 (Lidar) & \#13 (Vision) \\
        \midrule
        Client & shared gateway & robotaxi & forensic detail \\
        Rate [per s] & 6 & 20 & 12 \\
        Requires & \textit{denoise} & \textit{encode} & \textit{object} detector \\
        Hard SLOs & $c \leq 4$ workers & $P_{95} \leq 0.2$s, $c \leq 10$ & $q \geq 512$px, model 2 \\
        Optimized & qu. (1), lat. (0.5) & quality (1) & costs (1), lat. (0.1) \\
        \midrule
        Plan: chain & A1 & L4 & V1 \\
        quality & 12\,s & 40\,m & 512\,px \\
        workers & 1, 2, 1 ($c=4$) & 4, 2, 1, 2 ($c=9$) & 3, 1, 1 ($c=5$) \\
        bound [ms] & 126 & 198 & 1265 \\
        \bottomrule
    \end{tabular}
    \vspace{-10pt}
\end{table}

\section{Related Work}
\label{sec:related-work}
We group related work by how it obtains the performance of an application: (A) analytical models derive it from a formal description of the system, (B) application-level models learn it from end-to-end measurements, and (C) compositional models assemble it from models of the individual services. The first group needs the parameters of the exact system, the second must be benchmarked again after every change, and the third propagates predictions without their uncertainty; Pegasus instead learns each black-box service together with its epistemic uncertainty and composes the services analytically.

\subsection{Analytical Performance Models}
\label{subsec:rw-analytical-models}

Queueing theory is a classical tool for relating workload and capacity to response time~\cite{harchol2013performance}. For instance, Gandhi et al.~\cite{gandhi_optimal_2009} model servers as M/G/1 queues to find a power allocation that minimizes the mean response time: Layered Queueing Networks~\cite{franks_enhanced_2009} extend queueing networks to software services that hold one resource while waiting for another, as in nested client--server calls. Both target mean response times in steady state rather than tail probabilities (cf. Section~\ref{sec:motivation}, Question~\#2).
%
Stochastic Network Calculus (SNC)~\cite{fidler_guide_2015} instead bounds the \emph{probability} of exceeding a delay, provided that the MGFs of arrivals and service exist. 
For heavy-tailed traffic, power-law envelopes replace the MGFs at the price of considerably looser bounds~\cite{liebeherr_delay_2012}.
Iyer et al.~\cite{iyer_performance_2019} derive \emph{performance contracts} for chains of software network functions through symbolic analysis of their source code. As with worst-case execution time analysis~\cite{wilhelm2008worst}, this requires the source code, whereas microservices are typically deployed as opaque containers; moreover, the contracts bound the processing effort per packet, not the waiting time that accumulates under load (Question~\#1).
In all these models, the parameters (e.g., service rates or code paths) must be supplied for the exact system, and none expresses how reliable a prediction is for a service composition or configuration that was never benchmarked (Question~\#2).

\subsection{Application-Level Models}

A second line of work treats the application as one black box and learns its end-to-end performance from measurements.
\textit{Ernest}~\cite{venkataraman_ernest_2016} fits a small parametric model to short profiling runs of an analytics job and extrapolates its running time to larger datasets and clusters.
\textit{CherryPick}~\cite{alipourfard_cherrypick_2017} replaces the fixed model with a GP and uses its confidence intervals to choose the next cloud configuration to benchmark, and \textit{Microscaler}~\cite{yu_microscaler_2022} combines Bayesian optimization with a heuristic to find the number of workers at which a microservice meets its SLA.
Google's \textit{Autopilot}~\cite{rzadca_autopilot_2020} sets resource limits from moving-window statistics of past usage plus a safety margin.
%
These models need no knowledge of the application's structure, but replacing a service or changing the topology changes the modeled function itself, so the application must be benchmarked again (Question~\#1). Where uncertainty is modeled at all, as in \textit{CherryPick}, it steers the search towards a good configuration but it is not turned into a latency guarantee (Question~\#2).

\subsection{Compositional Models}

Predicting the quality of a composition from its services has a long tradition in service-oriented computing:
Gallotti et al.~\cite{gallotti_quality_2008} model activity diagrams annotated with per-service execution times and reliabilities supplied at design time, Wu et al.~\cite{wu_qos-satisfied_2013} predict with a hidden Markov model whether a composition of Cloud services satisfies the requested QoS, and Fanjiang et al.~\cite{fanjiang_search_2016} forecast the QoS of web services.
Geebelen et al.~\cite{geebelen_qos_2014} come closest to a guarantee: they simulate the composition on the monitored response times of its services and correct the predicted SLO quantile online, so that the violation frequency converges to the agreed level as observations accumulate.
All of these works assess compositions as currently deployed and do not learn QoS as a function of configuration and arrival rate, so they cannot cover a configuration without observations (Question~\#2).
The closest learned counterpart is \textit{Fluxion}~\cite{liang_modular_2023}, one of our baselines (Section~V-A): 
it chains one model per service into an inference graph, so that only the model of a scaled or replaced service is retrained. The graph, however, propagates point estimates whose errors accumulate in a way that its authors note is not trivial to derive; like the predictors in Section~\ref{subsec:research-challenges}, the result can err in either direction without revealing that a service model was queried at an unseen configuration (Question~\#2).

\section{Discussion, Limitations, and Future Work}
\label{sec:discussion}


This section answers the two questions of Section~\ref{sec:motivation} and discusses the design choices behind the answers, their limitations, and future work.
\textbf{Question~\#1}: 
\textit{Pegasus} bounds end-to-end tail latency in closed form: isolated benchmarks yield each service's execution-time model, Kingman's exponential bound adds the queueing time under the workload ($\lambda$, $C_a^2$), and a union bound composes the services. The bound held on all 15 compositions (Fig.~\ref{fig:results-b1}), at every utilization (Fig.~\ref{fig:results-b4a}), and for every arrival process with $C_a^2 > 0$ (Fig.~\ref{fig:results-b4b}).
%
\textbf{Question~\#2}: the epistemic margin turns limited evidence into bounds that are conservative where evidence is missing and tighten with more of it; at first, bounds were infinite with $\leq 5$ benchmark runs per service; with $\geq 50$ training runs, no seed was above $3\times$ the measured $P_{95}$ latency anymore (Fig.~\ref{fig:results-b2b}).

\vspace{4pt}
\noindent
\textbf{Generality vs.\ Bound Tightness.}
\textit{Pegasus} trades analytical slack (median $1.97\times$ over measured $P_{95}$) for zero-shot portability. Suppose you frequently change the service topology, or you swap one service with a different implementation: compositional predictors, such as Fluxion~\cite{liang_modular_2023}, require end-to-end training for every composition, whereas \textit{Pegasus} can simply plug in isolated service models across arbitrary DAGs in $\mathcal{O}(K)$ time.
This makes \textit{Pegasus} guarantees flexible.

\textit{Pegasus} slack is governed by three modeling choices: 
First, cyclic worker assignment (Assumption~\ref{asm:multi-server}) enables closed-form bounds for shared queues, which would otherwise produce an asymptotic bound for tracking the remaining work of all $c_i$ workers. 
Second, GP epistemic margins yield pessimistic means from sparse, isolated benchmarks alone, without any calibration on end-to-end samples; across 15 evaluated applications, two Lidar compositions fall furthest below their Bayesian-credible levels ($0.80$--$0.84$ in Table~\ref{tab:applications}), which might require a different GP kernel, or a conformal calibration step on held-out benchmarks.
Third, bounding every service according to external arrivals (Assumption~\ref{asm:internal-arrivals}) keeps the bounds decoupled from upstream topologies; \textit{Pegasus} was the only method holding at every utilization and arrival process $C_a^2 > 0$ (Fig.~\ref{fig:results-b4}), but its per-service guarantees can be conservative after bottlenecks (e.g., slow, single workers), and optimistic when service departures are more bunched than external arrivals (at $C_a^2 = 0$, Fig.~\ref{fig:results-b4b}). 
Therefore, in future work we plan to propagate analytical departure-process envelopes (e.g., Stochastic Network Calculus~\cite{fidler_guide_2015}) across multi-worker services to tighten bounds, while preserving closed-form inference.

\vspace{4pt}
\noindent
\textbf{Tail Distributions and Infrastructure Boundaries.}
Analyzing the queueing dynamics of a service takes only milliseconds ($\theta^*_i$, Section~\ref{subsec:queuing-dynamics}), making \textit{Pegasus} suitable for service optimization, where every candidate configuration must be bounded (Section~\ref{subsec:ex-service-optimization}). In exchange, \textit{Pegasus} guarantees---as implemented to date---impose requirements on the execution environment and the distribution of execution times.

\textit{Pegasus} scope is tied to three assumptions:
First, sub-Gaussian execution times (Assumption~\ref{asm:gaussian-execution-times}) keep the bound accurate where queueing dominates~\cite{kingman_single_1961}, but make it optimistic for heavy single-item tails~\cite{harchol2013performance}; timeouts $\tau$ bound execution times to $[0, \tau]$ and yield a certified MGF for Proposition~\ref{prop:light-tail}, though loose for large $\tau$, whereas power-law envelopes~\cite{liebeherr_delay_2012} cover unbounded tails at considerably looser bounds.
Second, a deterministic handover $\eta$ (Assumption~\ref{asm:handover}) approximately holds on our single-host testbed; across distributed nodes, Proposition~\ref{prop:composition} covers random hops through a quantile $\eta_j$ and its exceedance probability $\beta_j$ within $\epsilon$, which must be measured per network link.
Third, performance isolation (Assumption~\ref{asm:performance-isolation}) requires that no service is throttled; the map-reduce application violated it from $h \geq 4$ on (up to 55\% prediction error, Fig.~\ref{fig:results-b3b}). While preliminary work~\cite{sedlak_multi-dimensional_2026} predicted single-worker execution times according to provisioned resources, this does not directly transfer to multiple workers that share the service's CPU quota.
Hence, Assumptions~\ref{asm:performance-isolation},~\ref{asm:gaussian-execution-times},~and~\ref{asm:handover}, together with Assumption~\ref{asm:internal-arrivals} (external arrivals) could be relaxed to increase \textit{Pegasus} scope.
For future work, we therefore plan to extend our framework to stochastic network delays, heavy-tailed execution times, and multi-tenant hardware contention.


\section{Conclusion}
\label{sec:conclusion}



On-demand service composition needs latency guarantees for applications that have never been deployed, yet end-to-end benchmarks only exist after deployment. \textit{Pegasus} resolves this by splitting the problem: what must be learned---each service's execution time and the uncertainty of that estimate---comes from isolated benchmarks, whereas what can be derived---queuing and composition---follows analytically in closed form. Model uncertainty thereby becomes slack rather than hidden error. Across 15 compositions, \textit{Pegasus} held at a median $1.97\times$ the measured $P_{95}$ from roughly 50 benchmark runs per service, where the only other baseline that held everywhere required $4.94\times$, and it bounded a 63-service application in about 10\,s. Performance guarantees thus become a planning primitive: providers and agents can compare, provision, and verify compositions before deploying any of them.

\section*{Acknowledgments}

The authors acknowledge the use of AI tools (e.g., Claude Opus 5.5) to help draft and streamline parts of the text. All ideas, methods, and results are the authors' own work, and the authors take full responsibility for this article's content.

\bibliographystyle{IEEEtran}
\bibliography{references}

\vspace{-20pt}

\begin{IEEEbiography}[{\includegraphics[width=1in,height=1.25in,clip,keepaspectratio]{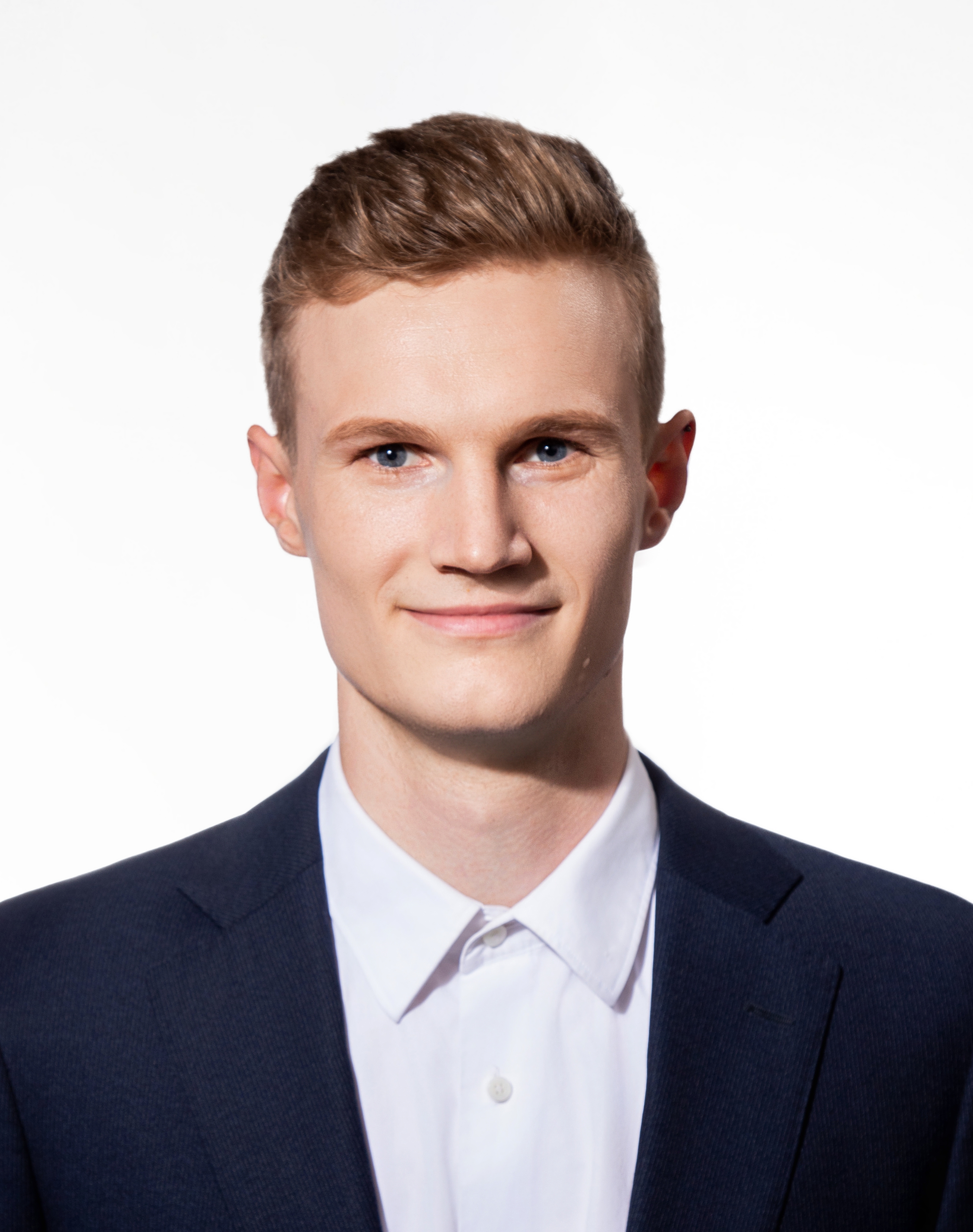}}]{Boris Sedlak} is a postdoctoral researcher at the Distributed Systems Group at TU Wien, Austria, where he received his PhD in 2025. Prior to that, he received his B.Sc. in Media Informatics at the University of Applied Sciences in St. P\"olten, and his M.Sc. in Software Engineering \& Internet Computing at the TU Wien. His research interests include edge intelligence, causal methods for the computing continuum, and service-oriented computing.
\end{IEEEbiography}

\vspace{-30pt}

\begin{IEEEbiography}[{\includegraphics[width=1in,height=1.25in,clip,keepaspectratio]{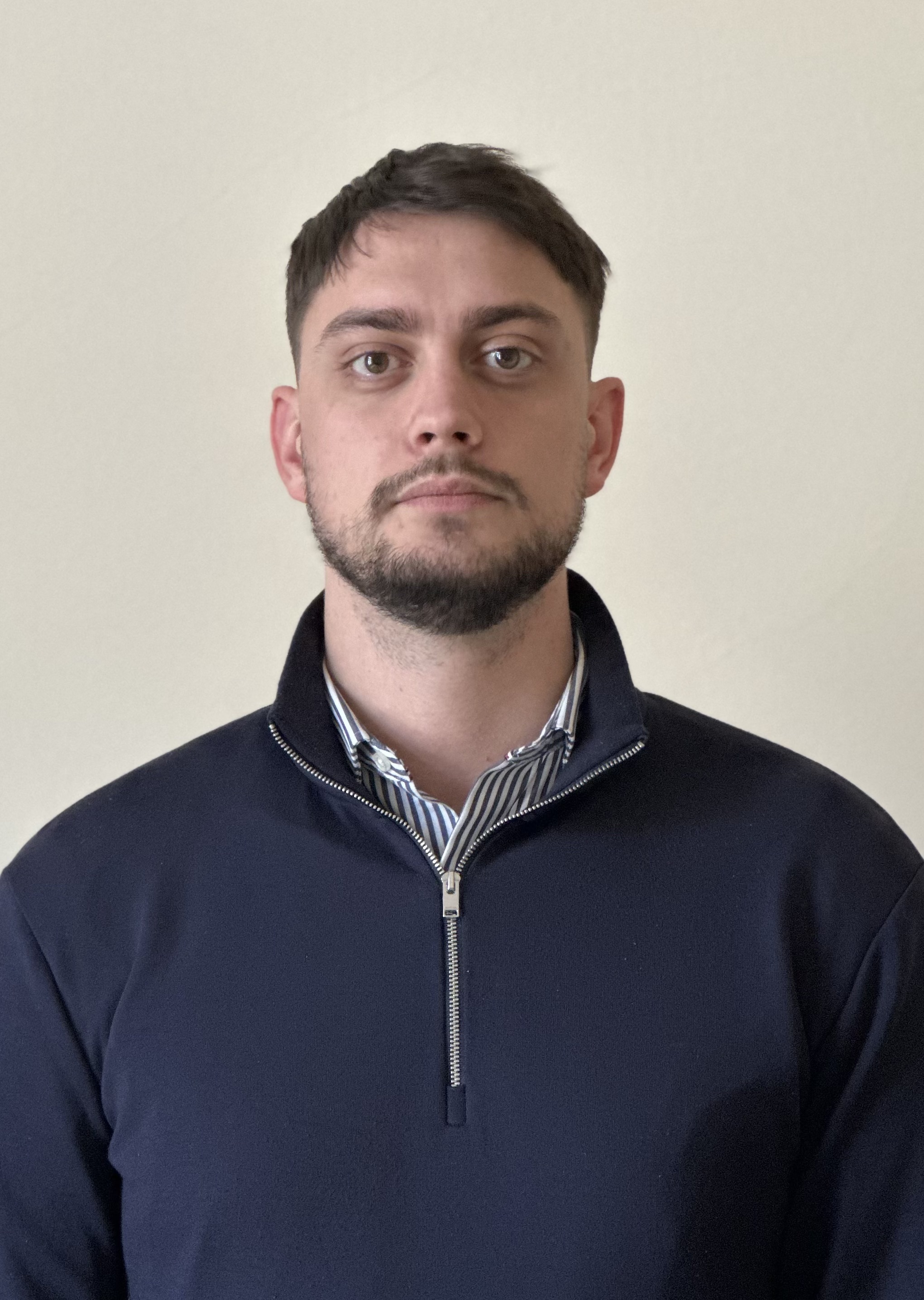}}]{Milos Gravara} is a PhD student at the Distributed Systems Group at TU Wien, Austria. Prior to his PhD, he completed his MSc and BSc in electrical and computer engineering at Faculty of Technical Sciences, University of Novi Sad. His research focuses on design, operation and optimization of distributed AI applications and techniques for efficient AI inference serving, including methods for modeling and estimating the performance of AI applications.  
\end{IEEEbiography}

\vspace{-30pt}

\begin{IEEEbiography}[{\includegraphics[width=1in,height=1.25in,clip,keepaspectratio]{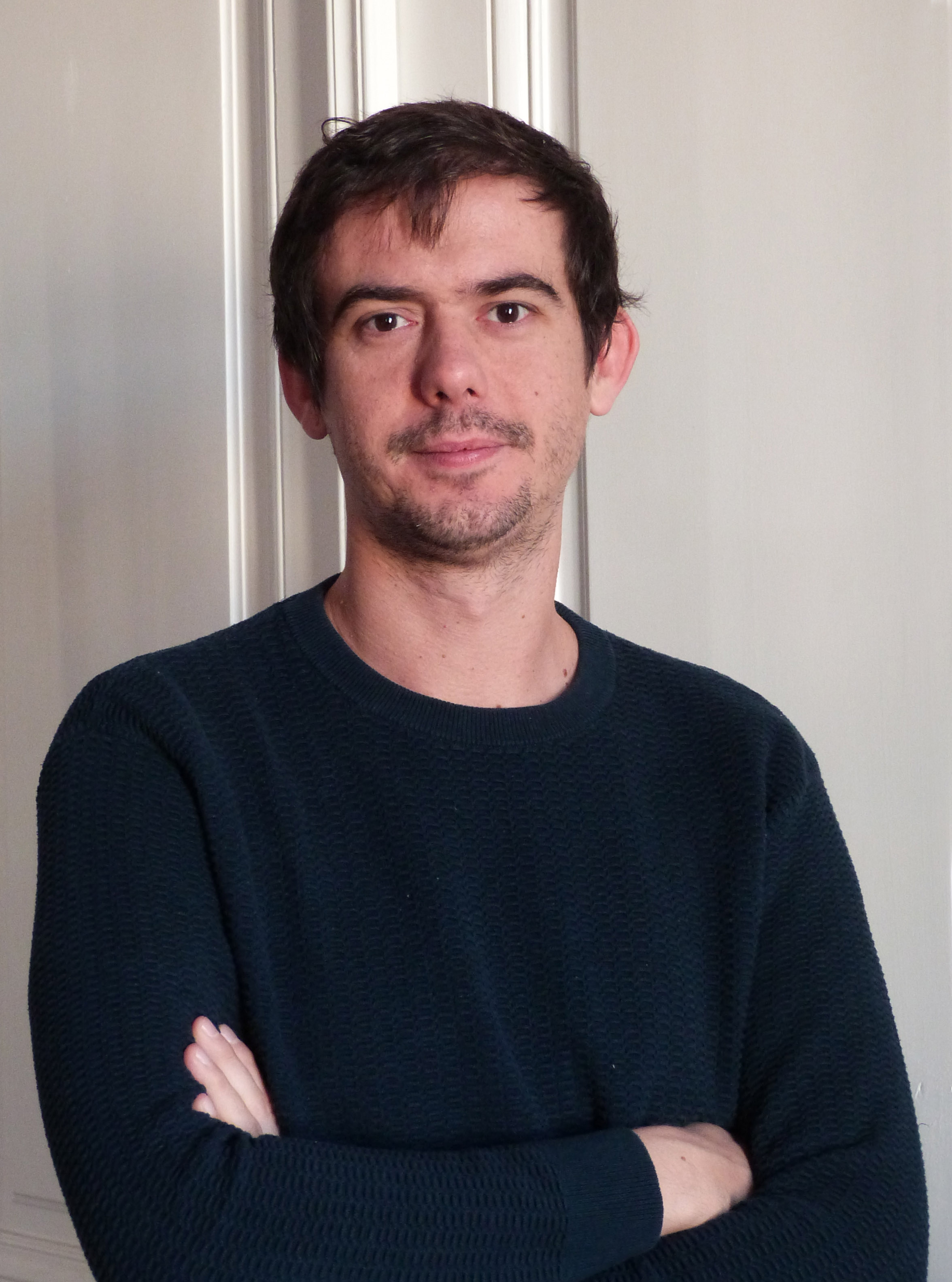}}]{Víctor Casamayor Pujol}
is a tenure-track assistant professor at Universitat Pompeu Fabra (UPF), Barcelona, Spain. Prior to that, he worked as a postdoctoral researcher in the Distributed Systems Group at TU Wien after having earned his PhD at UPF. His research interests revolve around self-adaptive methodologies for computing continuum systems, including SLO-based definitions, causal and machine learning inference, and robotics. 
\end{IEEEbiography}

\vspace{-30pt}

\begin{IEEEbiography}[{\includegraphics[width=1in,height=1.25in,clip,keepaspectratio]{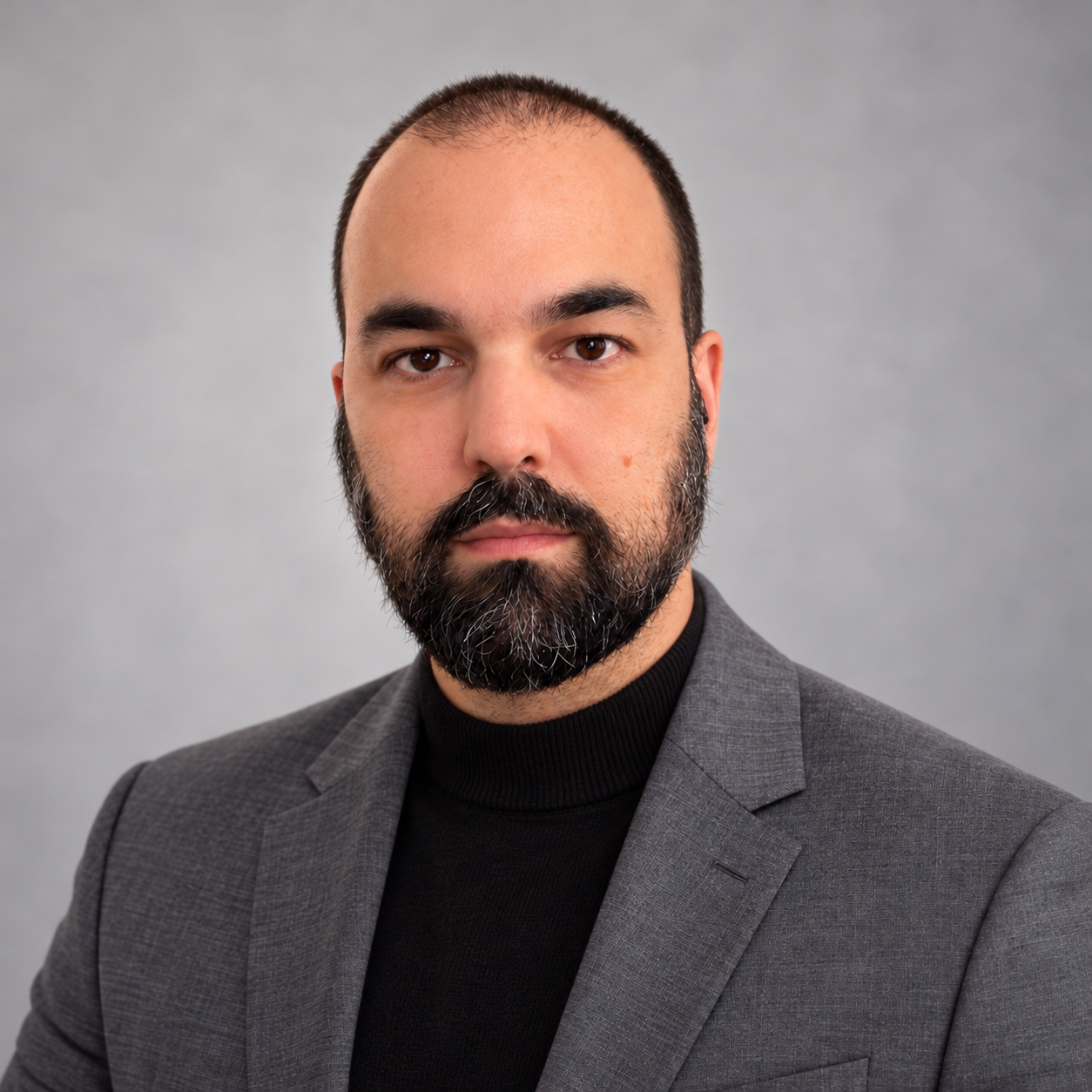}}]{Stefan Nastic} is an Assistant Professor on a tenure track at Distributed Systems Group, TU Wien. His research interests include distributed AI, Edge-Cloud-Space continuum, serverless computing, satellite computing, compound AI \& edge AI. He has a track record as a lead researcher, consultant, and technical coordinator working on various research and commercial projects for over a decade. 
\end{IEEEbiography}

\vspace{-30pt}

\begin{IEEEbiography}[{\includegraphics[width=1in,height=1.25in,clip,keepaspectratio]{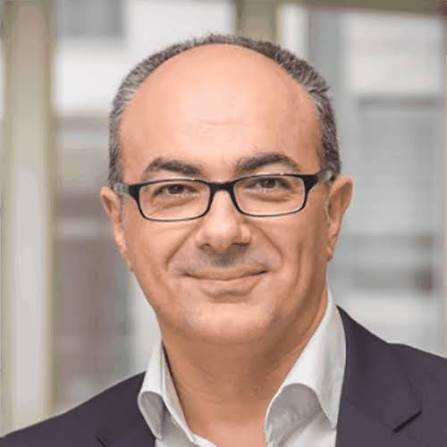}}]{Schahram Dustdar}
received his Ph.D. in business informatics from the University of Linz, Austria, in 1992. He is a full professor of computer science at TU Wien, Austria, where he heads the Distributed Systems Group.
He has been an associate editor for IEEE Transactions on Services Computing and ACM Transactions on the Web.
He has received several accolades, including the ACM Distinguished Scientist and IBM Faculty awards.
\end{IEEEbiography}

\appendices
\makeatletter
\twocolumn[{%
\section{Service Generation and Testbed Execution}
\label{apx:generator}
\vspace{4pt}
\begin{center}
\begin{tikzpicture}[font=\footnotesize,stage/.style={draw,rounded corners=2pt,align=center,inner sep=5pt},flow/.style={->,>=stealth}]
\node[anchor=west,font=\bfseries] at (0,0) {(a) Generating, verifying, and storing the \textit{face detection} service};
\node[stage,align=left] (brief) at (1.38,-1.32) {\textbf{Service specification}\\Detect faces in frames\\Reference: YuNet\\Frame height, model size};
\draw[rounded corners=2pt] (4.25,-2.62) rectangle (10.52,-.30);
\node[anchor=west,font=\bfseries] at (4.39,-.55) {\textit{face detection} service image};
\node[stage,fill=black!8,align=left,inner sep=4pt] (code) at (7.38,-1.30)
  {\texttt{init\_worker}: load YuNet once per worker\\
   \texttt{process}: return face boxes and scores per frame};
\node[align=left,anchor=west] at (4.39,-2.10) {\textbf{Shared runtime}\\FIFO queue, workers, HTTP forwarding, tracing};
\draw[flow] (brief.east) -- node[above,align=center,font=\scriptsize]{Claude\\Code} (code.west);
\node[stage,align=center] (verify) at (12.22,-1.32) {\textbf{Shared verifier}\\Run service tests\\and a trial run};
\node[stage] (store) at (15.46,-1.32) {\textbf{Service catalog}\\Store verified\\service version};
\draw[flow] (10.52,-1.32) -- (verify.west);
\draw[flow] (verify.east) -- node[above,font=\scriptsize]{pass} (store.west);
\node[anchor=west,font=\bfseries] at (0,-3.45) {(b) Deploying a composition and measuring its execution};
\begin{scope}[shift={(0.55,-4.12)}]
\clip (0,-4.15) -- (15.35,-4.15) -- (15.35,0.14)
      -- (9.82,0.14) -- (9.82,-0.99) -- (0,-0.99) -- cycle;
\node[anchor=south west,inner sep=0] at (0,-4.15) {\includegraphics[width=15.35cm]{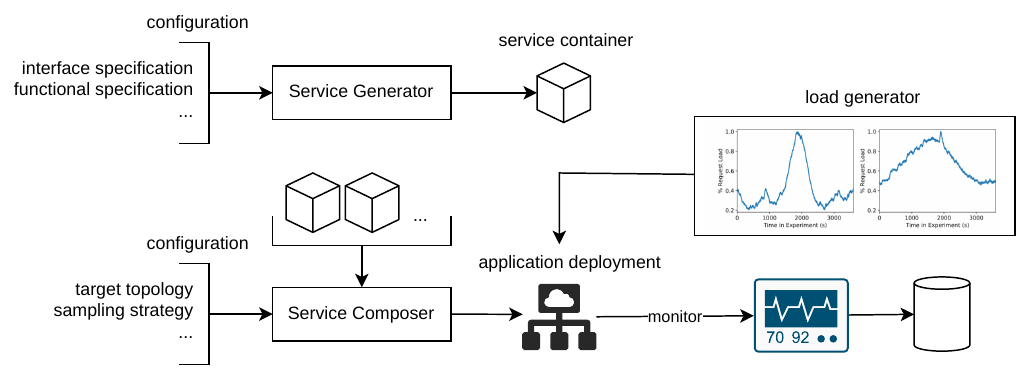}};
\node[fill=white,inner sep=2pt] at (5.55,-1.13) {Services selected from the catalog};
\end{scope}
\end{tikzpicture}
\def\@captype{figure}
\caption{A service version that passes verification is marked verified in the service catalog. The service composer uses the selected versions and topology to configure a deployment. The load generator drives the deployment while the monitor records the run. Panel (b) is adapted from the testbed repository\protect\footnotemark[1].}
\label{fig:testbed-service}
\end{center}
\vspace{10pt}
}]
\makeatother

\footnotetext[1]{\url{https://github.com/Gravarica/PRISM}}\setcounter{footnote}{1}

\textbf{Service generation.}
The coding agent (Claude Opus 5.5) receives a reference implementation and a service specification defining the task, input and output types, and software knobs. It adapts the reference to the testbed's service template by writing \texttt{init\_worker}, which prepares the state of one worker, and \texttt{process}, which processes one item. The testbed packages this code, its dependencies, and the shared runtime (FIFO queue, workers, forwarding, tracing) into a Docker image; this process is illustrated in Fig.~\ref{fig:testbed-service}a.

\textbf{Service verification.}
The agent also writes a service-specific test, \texttt{test\_proof}, that exercises \texttt{process} on sample data. A shared verifier checks the declared knobs against the specification, builds the image, runs the tests inside it, and confirms that every request completes in a short trial run. A passing version is marked \textit{verified} in the service catalog; a failing check yields a report used to revise the implementation.

\textbf{Chain deployment and execution.}
Fig.~\ref{fig:testbed-service}b shows how an application is deployed and executed. A topology file lists the services and directed edges of an application. For each edge, the testbed checks that the receiver accepts the sender's output type, then generates a Docker Compose file with one container per service and its successor addresses (e.g., the successor of \textit{face detection} is \textit{edge detection} in V5 and \textit{transform} in V2, with the same processing function). The load generator sends items to the first service according to the configured arrival process, independently of earlier completions. Each service has one FIFO queue shared by its workers; a free worker takes the oldest item, and the finished request identifier is handed to the successor, while the monitor records the run.

\textbf{Latency measurement.}
For each item, the runtime timestamps queue arrival and the start and return of \texttt{process} on one monotonic clock. These yield the waiting time $Q_i$, the execution time $Y_i$, and the service latency $W_i=Q_i+Y_i$. In an isolated benchmark, the mean and standard deviation of $Y_i$ after warm-up form one training observation per configuration and arrival rate. For a deployed chain, a CSV file records each service visit and each request from external arrival to completion, linked by request identifier. The empirical 95th percentile of these end-to-end latencies is the measured $P_{95}$ against which we evaluate the predicted bound.

\textbf{Example.}
For \textit{face detection} (Fig.~\ref{fig:testbed-service}a), the agent receives a YuNet reference and a specification with a video frame as input, bounding boxes and scores as output, and two knobs: frame height and model size. It writes \texttt{init\_worker} to load the selected model and \texttt{process} to apply it to one frame. In V5, the composer generates a Compose entry that runs the verified image with one worker and sets edge detection as its successor.

%

\makeatletter
\twocolumn[{%
\section{Detailed Description of Services and Compositions}
\label{apx:services}
\begin{center}
    \def\@captype{table}
    \caption{Services per application. \textit{Counterpart} is the operator of the reference pipelines, cited per application, that the service implements. \textit{Data Quality}\ is the data quality range covered by the benchmarks, \textit{Proc.}\ the range of the median processing time of an item over the benchmarked configurations with one worker, and \textit{Runs} the number of valid benchmark runs with 1--4 workers.}
    \label{tab:apx-services}
    \footnotesize
    \setlength{\tabcolsep}{4pt}
    \begin{tabular}{@{}l p{0.32\textwidth} l l l r r@{}}
        \toprule
        {Service} & {Function} & {Counterpart} & {Output} & {Data Quality} & {Proc.\ [ms]} & {Runs} \\
        \midrule
        \multicolumn{7}{@{}l}{\textit{Audio} (data quality: clip length, seconds; reference: speech recognition front ends such as Kaldi~\cite{povey_kaldi_2011})} \\
        \textbf{resample} & resamples, removes offset, normalizes loudness & polyphase resampling & audio & 2--12 & 0.6--3.9 & 200 \\
        \textbf{denoise} & suppresses background noise in the spectrum & spectral subtraction & audio & 2--12 & 6.4--35 & 194 \\
        \textbf{MFCC} & computes a mel spectrogram and MFCC features & Kaldi MFCC & features & 2--12 & 0.9--4.7 & 200 \\
        \textbf{voicedetect} & returns the start and end times of speech segments & likelihood-ratio VAD & JSON & 3--12 & 4.3--16 & 200 \\
        \textbf{pitch} & estimates the pitch of the voice per frame & autocorrelation pitch & pitch & 2--12 & 7.6--31 & 187 \\
        \textbf{transcribe} & transcribes speech to text (small model) & Kaldi decoder & text & 2--12 & 337--983 & 164 \\
        \textbf{encode} & encodes a clip as a compressed audio file & FLAC codec & bytes & 2--12 & 1.6--9.1 & 200 \\
        \midrule
        \multicolumn{7}{@{}l}{\textit{Lidar} (data quality: max.\ distance, meters; reference: point-cloud perception of Autoware~\cite{kato_autoware_2018} and PCL~\cite{rusu_3d_2011})} \\
        \textbf{voxel} & downsamples a scan to one point per voxel & VoxelGrid filter & points & 8--40 & 1.9--9.0 & 197 \\
        \textbf{ground} & fits the ground plane by random trials, removes it & RANSAC plane fit & points & 8--40 & 17--47 & 194 \\
        \textbf{cluster} & clusters the points, returns one box per object & Euclidean clustering & JSON & 6--40 & 0.2--16 & 199 \\
        \textbf{normals} & estimates the surface normal of every point & normal estimation & normals & 6--40 & 1.8--46 & 198 \\
        \textbf{register} & aligns a scan with the previous one & point-to-point ICP & JSON & 6--38 & 1.0--45 & 189 \\
        \textbf{birdview} & renders a bird's-eye-view image of the scan & BEV projection & image & 6--40 & 1.1--3.2 & 197 \\
        \textbf{encode} & quantizes and packs the point coordinates & Morton-order coding & bytes & 6--38 & 3.2--18 & 200 \\
        \midrule
        \multicolumn{7}{@{}l}{\textit{Vision} (data quality: frame height, pixels; for object and face also the model size; reference: video analytics pipelines~\cite{zhang_live_2017,jiang_chameleon_2018,romero_llama_2021})} \\
        \textbf{object} & detects objects (YOLOv10): boxes, classes, scores & object detection & JSON & 160--640; 1--2 & 13--320 & 182 \\
        \textbf{face} & detects faces (YuNet): boxes and scores & face detection & JSON & 256--640; 1--2 & 7.6--195 & 171 \\
        \textbf{edge} & finds edges (bilateral, Canny) and their contours & Canny edges & JSON & 160--640 & 0.9--6.2 & 200 \\
        \textbf{motion} & returns the regions moved since the previous frame & frame differencing & JSON & 160--640 & 0.8--6.0 & 200 \\
        \textbf{QR} & decodes QR codes, draws them onto the frame & QR decoding & image & 192--608 & 1.5--9.1 & 200 \\
        \textbf{transform} & resizes a frame, corrects its colors and geometry & frame preprocessing & image & 192--640 & 7.1--41 & 200 \\
        \textbf{compress} & encodes a frame as a compressed image & JPEG encoding & bytes & 160--608 & 0.2--1.0 & 181 \\
        \textbf{denoise} & removes noise, keeps edges (bilateral filter) & bilateral filtering & image & 160--640 & 1.4--22 & 198 \\
        \bottomrule
    \end{tabular}
\end{center}
\vspace{6pt}
}]
\makeatother

\noindent
\textbf{Services.}
For audio services, the items are LibriSpeech \textit{dev-clean} clips of at least 12\,s\footnote{\url{https://www.openslr.org/12}}, for lidar they are scans of the KITTI recording \texttt{2011\_09\_26\_drive\_0001\_sync}\footnote{\url{https://www.cvlibs.net/datasets/kitti/raw_data.php}}, and for vision they are frames of public videos (e.g., Youtube\footnote{\url{https://www.youtube.com/watch?v=jvRDlJvG8E8}}). The data quality sets the processed clip length, the radius around the car within which points are kept, and the height to which a frame is resized. Audio and lidar services build on NumPy and SciPy, vision services on OpenCV, plus soundfile (audio encode), pyzbar (QR), Pillow (compress), and ONNX Runtime (object). Pretrained models: Vosk\footnote{\url{https://alphacephei.com/vosk/models}} (transcribe), YOLOv10\footnote{\url{https://github.com/THU-MIG/yolov10}} (object), and YuNet\footnote{\url{https://github.com/opencv/opencv_zoo/tree/main/models/face_detection_yunet}} (face). For object and face, the model size is a second data quality knob: 1 selects a small model, 2 a larger one. Other knobs stay at their default.



\vspace{3pt}
\noindent
\textbf{Example.}
%
Table~\ref{tab:apx-trace} follows the item with the median end-to-end latency among the 415 items of a V5 run (576\,px, model size 1, one worker per service). Four services return JSON, QR the annotated frame, and the compress service a JPEG. The 157\,ms of the item are the sum of the times in the table; processing at the object detector takes two thirds of it. 
Notice also the handover time for passing frames between services; which we approximated through a global constant $\eta = 1.5\; \text{ms}$.




\makeatletter
\begin{center}
    \def\@captype{table}
    \caption{One item of V5: output and its size, and the time (ms) waited in the queue, handed over, and processed per service.}
    \label{tab:apx-trace}
    \footnotesize
    \setlength{\tabcolsep}{4pt}
    \begin{tabular}{@{}l l r r r r@{}}
        \toprule
        {Service} & {Output} & {Size} & {Wait} & {Handover} & {Proc.} \\
        \midrule
        \textbf{motion} & JSON (moved regions) & -- & 0.3 & -- & 5.6 \\
        \textbf{QR} & raw image (annotated) & 1.77\,MB & 0.4 & 1.9 & 8.1 \\
        \textbf{object} & JSON (detections) & -- & 3.8 & 1.3 & 102.7 \\
        \textbf{face} & JSON (faces) & -- & 0.4 & 1.5 & 21.2 \\
        \textbf{edge} & JSON (contours) & -- & 0.4 & 1.5 & 5.6 \\
        \textbf{compress} & JPEG & 38.8\,kB & 0.4 & 1.3 & 1.0 \\
        \midrule
        \multicolumn{5}{@{}l}{end-to-end latency} & 157.3 \\
        \bottomrule
    \end{tabular}
\end{center}
\makeatother

%

\makeatletter
\twocolumn[{%
\section{Evaluated Scenarios and their SLOs}
\label{apx:scenarios}
\begin{center}
    \def\@captype{table}
    \caption{The 15 scenarios of Section~\ref{subsec:ex-service-optimization} and their plans. \textit{Rate}: arrival rate (items/s); \textit{Requires}: the service that the composition must contain; \textit{Optimized}: the free dimensions with their weights (cost and latency are minimized, quality maximized); \textit{Plan}: the chosen composition, with its data quality (\textit{Data Q.}, and model size) and the workers per service in chain order; \textit{Bound}: the predicted Pegasus P95 bound; \textit{P95}: the measured P95 end-to-end latency, both in ms. $^\dagger$Best effort: no configuration meets the SLO.}
    \label{tab:apx-scenarios}
    \footnotesize
    \setlength{\tabcolsep}{4pt}
    \begin{tabular}{@{}r l r l l l | l l l r r@{}}
        \toprule
        {\#} & {Scenario} & {Rate} & {Requires} & {Hard Constraints} & {Optimized} & {Plan} & {Data Q.} & {Workers} & {Bound} & {P95 [ms]} \\
        \midrule
        \multicolumn{11}{@{}l}{\textit{Audio} (data quality: clip length, seconds)} \\
        \textbf{1} & shared gateway & 6 & denoise & $\le$ 4 workers & latency (0.5), quality (1) & A1 & 12 & 1/2/1 & 126 & 72 \\
        \textbf{2} & voice assistant & 6 & voicedetect & P95 $\le$ 50\,ms & cost (1), quality (0.2) & A2$^\dagger$ & 2 & 1/4/1 & 80 & 26 \\
        \textbf{3} & music archive & 3 & encode & $q \ge$ 10\,s & cost (1), latency (0.1) & A2 & 10 & 1/1/1 & 179 & 78 \\
        \textbf{4} & call analytics & 6 & voicedetect & $\le$ 6 workers, $q \ge$ 6\,s & latency (1) & A2 & 6 & 4/1/1 & 100 & 62 \\
        \textbf{5} & conferencing & 6 & denoise & P95 $\le$ 150\,ms & cost (1), quality (0.5) & A1 & 12 & 1/2/1 & 126 & 72 \\
        \midrule
        \multicolumn{11}{@{}l}{\textit{Lidar} (data quality: max.\ distance, meters)} \\
        \textbf{6} & delivery robot & 12 & cluster & $\le$ 6 workers & latency (1), quality (1) & L1 & 40 & 1/4/1 & 144 & 102 \\
        \textbf{7} & collision avoidance & 12 & ground & P95 $\le$ 80\,ms & cost (1), quality (1) & L2 & 8 & 2/1/1 & 79 & 58 \\
        \textbf{8} & HD mapping & 12 & register & $q \ge$ 30\,m & cost (1), latency (0.1) & L3 & 30 & 1/1/1 & 247 & 130 \\
        \textbf{9} & fleet perception & 15 & normals & P95 $\le$ 250\,ms & cost (1), quality (0.5) & L2 & 38 & 2/3/1 & 249 & 142 \\
        \textbf{10} & robotaxi & 20 & encode & $\le$ 10 workers, P95 $\le$ 200\,ms & quality (1) & L4 & 40 & 4/2/1/2 & 198 & 126 \\
        \midrule
        \multicolumn{11}{@{}l}{\textit{Vision} (data quality: frame height, pixels; model size)} \\
        \textbf{11} & edge box & 15 & object & $\le$ 6 workers & latency (0.5), quality (1) & V1 & 608; 1 & 3/2/1 & 332 & 236 \\
        \textbf{12} & interactive AR & 30 & face & P95 $\le$ 100\,ms & cost (1), quality (0.5) & V2 & 352; 1 & 1/1/1 & 99 & 58 \\
        \textbf{13} & forensic detail & 12 & object & $q \ge$ 512\,px, model size 2 & cost (1), latency (0.1) & V1 & 512; 2 & 3/1/1 & 1265 & 888 \\
        \textbf{14} & retail analytics & 15 & QR & P95 $\le$ 250\,ms & cost (1), quality (0.5) & V4 & 608 & 2/1/1/1/1 & 247 & 125 \\
        \textbf{15} & traffic monitoring & 25 & motion & $\le$ 10 workers & latency (1), quality (1) & V4 & 640 & 4/3/1/1/1 & 231 & 139 \\
        \bottomrule
    \end{tabular}
\end{center}
\vspace{6pt}
}]
\makeatother

\noindent
\textbf{SLO dimensions.}
A configuration of a composition sets the shared data quality $q$, the workers $c_k \in \{1, \dots, 4\}$ of every service $k$ (with $c_k + 0.5$ cores), and the model size of every detector. Its \textit{cost} is the total number of workers $\sum_k c_k$, its \textit{latency} the Pegasus bound on the P95 end-to-end latency at the scenario's arrival rate, and its \textit{quality} the data quality $q$ and, for vision, the smallest model size among its detectors. A scenario constrains one or two dimensions (Table~\ref{tab:apx-scenarios}); the others are free and are optimized.

\vspace{3pt}
\noindent
\textbf{Planning.}
The planner evaluates every grid configuration of every composition that contains the required service ($q$ on the grid of Appendix~\ref{apx:services}). Since a node bound depends only on the knobs of its own service, the bound of a configuration is a sum of precomputed node bounds. Configurations that violate a constraint or overload a service (no finite bound) are infeasible. Among the feasible ones, the plan minimizes $\sum_d w_d\, d / \tilde{d}$ over the free dimensions $d$, with quality negated: $w_d$ is the weight of the scenario, and $\tilde{d}$ the median of $d$ over all feasible configurations of the candidate compositions, so that a weight applies to a relative change. The constrained dimensions enter with the weight $10^{-3}$, which only breaks ties. If no configuration meets the SLOs, the plan is the configuration with the smallest bound among those that meet the other constraints (best effort). Every plan is deployed on the testbed and measured in 50 runs at the arrival rate of its scenario; \textit{P95} is computed over the completed requests of all runs. Every bound lies above its measured P95, and every latency SLO is met, also by the best-effort plan.

\clearpage
\section{Proofs of the Service Latency Bound}
\label{apx:proofs}

This appendix shows that the latency bound of a service holds for every
light-tailed execution time and reaches every target percentile.

Let us consider one worker in stationarity, either at a single-worker service or under cyclic assignment (Assumption~\ref{asm:multi-server}). Let $A$ be the gap between successive arrivals to this worker, which is the sum of $c_i$ consecutive gaps $T$ under cyclic assignment. We assume that service execution times are i.i.d., independent of the renewal gaps (Assumptions~\ref{asm:load-independence} and~\ref{asm:renewal-arrivals}), and that $\mathbb{E}[Y_i]<\mathbb{E}[A]$. If $M_i$ is finite at some positive rate, then:
\begin{equation}
  \phi_i(0)=1
  \quad\text{and}\quad
  \phi_i'(0)=\mathbb{E}[Y_i]-\mathbb{E}[A]<0 .
  \label{eq:app-stability}
\end{equation}

Thus $\phi_i(\theta)<1$ for all sufficiently small positive $\theta$. Gaussian, bounded, exponential, and gamma execution times have a finite MGF at some positive rate.
Heavy-tailed execution times, such as lognormal ones, have an infinite MGF at every positive rate and therefore admit no exponential bound.

\begin{proposition}[Light-tailed latency bound]\label{prop:light-tail} Under these assumptions, let $\theta>0$ satisfy

\begin{equation}
  \phi_i(\theta)=M_i(\theta)\,\mathbb{E}\bigl[e^{-\theta A}\bigr]\le 1 .
  \label{eq:app-feasible}
\end{equation}

Then, for every threshold $d\ge 0$,
\begin{equation}
  P(W_i>d)
  \le \mathbb{E}\bigl[\min\{1,e^{-\theta(d-Y_i)}\}\bigr]
  \le e^{-\theta d}M_i(\theta) .
  \label{eq:app-light-tail}
\end{equation}
\end{proposition}

\begin{proof}
Let $X_n=Y_n-A_n$ denote the service time of item $n$ minus the gap to the next item at the same worker. The waiting times follow the reflected Lindley recursion:
\begin{equation}
  Q_{n+1}=\max\{0,\,Q_n+X_n\} .
  \label{eq:app-lindley}
\end{equation}

The increments $X_n$ are i.i.d.\ because the execution times and the gaps are i.i.d.\ and independent of each other. Hence $\mathbb{E}[e^{\theta X_n}]=\phi_i(\theta)\le 1$, and
\begin{equation}
  Z_n=\exp\Bigl(\theta\sum_{j=1}^{n}X_j\Bigr)
  \label{eq:app-supermartingale}
\end{equation}
is a nonnegative supermartingale that starts at $Z_0=1$.
By Eq.~\eqref{eq:app-lindley}, the stationary waiting time $Q_i$ of the stable queue has the distribution of the supremum of the partial sums $\sum_{j=1}^{n}X_j$ over $n\ge 0$. Ville's maximal inequality applied to Eq.~\eqref{eq:app-supermartingale} then gives
\begin{equation}
  P(Q_i>w)\le e^{-\theta w}
  \qquad\text{for every } w\ge 0 ,
  \label{eq:app-waiting}
\end{equation}
which is Eq.~\eqref{eq:kingman}.

The waiting time depends only on the items before the tagged item, so it is independent of the execution time $Y_i$ of the tagged item. Conditioning on $Y_i$ and applying Eq.~\eqref{eq:app-waiting} gives:

\begin{equation}
  P(Q_i+Y_i>d)
  =\mathbb{E}\bigl[P(Q_i>d-Y_i\mid Y_i)\bigr]
  \le\mathbb{E}\bigl[\min\{1,e^{-\theta(d-Y_i)}\}\bigr] ,
  \label{eq:app-condition}
\end{equation}
and dropping the minimum gives the second inequality of
Eq.~\eqref{eq:app-light-tail}.
\end{proof}

Both the feasibility test of Eq.~\eqref{eq:app-feasible} and the exponential latency bound remain valid if $M_i(\theta)$ is replaced by a certified upper bound on $\mathbb{E}[e^{\theta Y_i}]$ at the chosen rate. Evaluating the middle expression of Eq.~\eqref{eq:app-light-tail} in closed form as Eq.~\eqref{eq:latency-tail} additionally uses the Gaussian
item model of Eq.~\eqref{eq:belief}.

\begin{proposition}[Arbitrary target percentile]\label{prop:percentile}

Under the assumptions of Proposition~\ref{prop:light-tail}, let $\theta_i>0$ satisfy $\phi_i(\theta_i)\le 1$.
For every service budget $0<\alpha_i<1$, the threshold

\begin{equation}
  d_i=\frac{\log M_i(\theta_i)-\log\alpha_i}{\theta_i}
  \label{eq:app-threshold}
\end{equation}
satisfies $P(W_i>d_i)\le\alpha_i$.
\end{proposition}

\begin{proof}

Substituting Eq.~\eqref{eq:app-threshold} into the right-hand side of Eq.~\eqref{eq:app-light-tail} gives exactly $\alpha_i$.
\end{proof}

\begin{proposition}[End-to-end bound]\label{prop:composition}
For a chain of $K$ services, suppose each service $s_i$ satisfies Proposition~\ref{prop:percentile} for the arrivals it receives with budget $\alpha_i$, and each hop $j < K$ has handover delay $H_j$ with $P(H_j > \eta_j) \le \beta_j$ ($\beta_j = 0$ if deterministic). If $\sum_{i=1}^K \alpha_i + \sum_{j=1}^{K-1} \beta_j \le \epsilon$ for $0 < \epsilon < 1$, then $d_S = \sum_{i=1}^K d_i + \sum_{j=1}^{K-1} \eta_j$ satisfies
\begin{equation}
  P(D_S > d_S) \le \epsilon .
  \label{eq:app-composition}
\end{equation}
\end{proposition}

\begin{proof}
Since $D_S = \sum_{i=1}^K W_i + \sum_{j=1}^{K-1} H_j$, exceeding $d_S$ requires $W_i > d_i$ for some $i$ or $H_j > \eta_j$ for some $j$. Boole's union gives $P(D_S > d_S) \le \sum_{i=1}^K \alpha_i + \sum_{j=1}^{K-1} \beta_j \le \epsilon$.
\end{proof}

When handovers have a finite deterministic upper bound ($\eta_j = \eta$, $\beta_j = 0$), taking $\alpha_i = \epsilon/K$ recovers Eq.~\eqref{eq:union} and yields a finite end-to-end threshold for every $0 < \epsilon < 1$~\cite{harchol2013performance}. For random handovers, their exceedance probabilities $\beta_j$ can simply be included in the total budget $\epsilon$. If \textit{Pegasus} finds no feasible positive rate, it returns an infinite bound. Finally, for the Gaussian model, the threshold of Eq.~\eqref{eq:app-threshold} provides a valid upper endpoint for bisection on Eq.~\eqref{eq:latency-tail}.


\end{document}